\documentclass[twocolumn]{aastex631}

\newcommand\latex{La\TeX}

\definecolor{cadmiumgreen}{rgb}{0.0, 0.42, 0.24}

\usepackage{comment}
\usepackage{float}
\usepackage{amsmath}
\usepackage{changepage}

\providecommand{\cqg}{CQGra}

\begin{document}

\title{Gravitational Waves, Neutrinos and Light Curves of Black Hole Supernovae}

\correspondingauthor{Oliver Eggenberger Andersen}
\email{oliver.e.andersen@astro.su.se}

\author[0000-0002-9660-7952]{Oliver Eggenberger Andersen}
\affil{The Oskar Klein Centre, Department of Astronomy,
Stockholm University, AlbaNova, SE-106 91
Stockholm, Sweden}

\author[0000-0002-8228-796X]{Evan O'Connor}
\affil{The Oskar Klein Centre, Department of Astronomy,
Stockholm University, AlbaNova, SE-106 91
Stockholm, Sweden}

\author[0000-0001-6773-7830]{Shuai Zha}
\affil{International Centre of Supernovae (ICESUN), Yunnan Key Laboratory of Supernova
Research, Yunnan Observatories, Chinese Academy of Sciences (CAS), Kunming 650216,
People's Republic of China}

\author[0000-0002-4747-8453]{Haakon Andresen}
\affil{The Oskar Klein Centre, Department of Astronomy,
Stockholm University, AlbaNova, SE-106 91
Stockholm, Sweden}

\begin{abstract}
Multidimensional core-collapse simulations that follow the explosion for several seconds
increasingly find black hole supernovae (BHSNe), in which the proto-neutron star (PNS)
collapses to a black hole (BH) while the explosion is still developing.
We present the gravitational wave, neutrino and light-curve signatures of 18 BHSNe simulated
in two-dimensional axisymmetry. The progenitors span 20--60\,$M_\odot$, form a BH
0.75--4.7\,s after bounce, and explode with energies of $2\times10^{49}$--$3\times10^{51}$\,erg.
With tracer-particle nucleosynthesis and the SNEC code, we compute the first light curves for
a suite of BHSNe. The models up to 45\,$M_\odot$ resemble Type IIP supernovae, eject up to
0.15\,$M_\odot$ of $^{56}$Ni, and show no clear sign of the BH, although some eject so little
oxygen that nebular spectra would underestimate their progenitor mass. The least energetic
models give faint, nearly year-long plateaus with no radioactive tail. We follow
the PNS oscillations up to 10\,kHz in the gravitational waves, PNS radius and central
density. Besides the dominant ridge, identified by perturbation analysis as the $g_1$ mode
below the power gap and the f-mode above it and reaching 2.3--4.1\,kHz at BH formation, these
reveal p-mode overtones and further modes, not all quadrupolar, reaching from the
surface into the core. These include the fundamental radial mode, whose frequency falls
towards zero as the PNS approaches its maximum mass. It imprints on the neutrinos, modulating the
IceCube count rate by up to 2\%, with an expected single-trial significance of $4.5\sigma$ for a source at
3.5\,kpc without flavor conversion.
\end{abstract}

\section{Introduction}
\label{sec:intro}

With the growth of computational power in recent years, multidimensional simulations of core
collapse have been pushed further in time, and many now follow the explosion for several
seconds after bounce \citep{mueller:17,bollig:21,witt:21,vartanyan:23b,burrows:24,sykes:25,
eggenberger_andersen:26}. In multidimensional models, the accretion of the collapsing
core onto the proto-neutron star (PNS) and the explosion do not follow one another but run
side by side. Once neutrino
heating revives the shock, buoyant plumes drive the explosion outwards along some directions,
while narrow downflows keep feeding the PNS along others
\citep{mueller:15b,janka:16a,mueller:20,burrows:21}. If the accretion lasts long enough, the PNS
exceeds its maximum mass and collapses to a black hole (BH) while the explosion is still under
way \citep{pan:18,kuroda:18,walk:20,pan:21,powell:21,rahman:22,sykes:23}. Black hole
supernovae (BHSNe), the term we use for core-collapse events in which BH formation occurs
during the simultaneous infall and explosion development \citep{eggenberger_andersen:25},
have emerged as a natural outcome of multidimensional simulations as these calculations have
been extended to seconds after bounce
\citep{chan:18,chan:20,burrows:23,eggenberger_andersen:25,sykes:25,burrows:25}. Unlike in
fallback supernovae, where ejected matter falls back and turns the neutron star into a BH tens of seconds
to hours later \citep{colgate:71,chevalier:89b,fryer:99,zhang:08,moriya:10,wong:14,ertl:20}, the BH in a
BHSN grows by direct accretion from the collapsing star while the explosion is still being
powered. In these events, the formation of the BH affects the explosion to varying degrees.
Material that would otherwise have been ejected, had the PNS kept powering the explosion,
falls into the BH instead, and this shapes the explosion energy, the ejecta mass, and the
composition of the ejecta. Nevertheless, the part of the explosion that developed before the
BH formed can remain strong enough to blow up the star.

Until recently, BHSNe had been found only in a few simulations of rare, very massive stars with
ultra-compact cores \citep{chan:18,burrows:23,eggenberger_andersen:25,sykes:25}, spanning
40--95\,$M_\odot$ and core compactnesses of $\xi_{2.5}\approx0.5$--$1.3$ where reported
\citep[][see Equation~\ref{eq:compactness}]{oconnor:11}. This picture is changing. A BHSN
has now been found in a three-dimensional (3D) simulation of a 19.56\,$M_\odot$
star \citep{burrows:25}, and in a set of 23 two-dimensional (2D) simulations of progenitors
between ${\sim}19$ and $60\,M_\odot$, 18 ended as BHSNe, with explosion energies from
${\sim}2\times10^{49}$ to ${\sim}3\times10^{51}$\,erg and BH masses from ${\sim}3$ to
${\sim}26\,M_\odot$ \citep{eggenberger_andersen:26}. We caution
against reading these results as singling out a particular range of initial masses as BHSN
candidates. The mapping from zero-age main sequence (ZAMS) mass to the core structure at
collapse depends on many aspects of stellar evolution, such as mass loss \citep{sukhbold:18},
rotation \citep{limongi:18}, binary interaction \citep{schneider:21}, nuclear reaction rates
\citep{tur:07}, convective boundary mixing \citep{whitehead:26}, and numerical choices
\citep{farmer:16}. What these models do show is that progenitors with
$\xi_{2.5}\gtrsim0.4$ can form a BH
after shock revival, which makes them the prime BHSN candidates
\citep{eggenberger_andersen:26}. If the thermal part of the nuclear equation of state (EOS) is
softer than currently expected, this threshold may move to lower compactness
\citep{schneider:20,eggenberger_andersen:25}. If a sizeable share of massive stars ends
this way, BHSNe help shape the BH mass distribution
\citep{mandel:20b,mandel:21,eggenberger_andersen:26} now being mapped by X-ray binaries and
gravitational wave (GW) detections \citep{corral-santana:16,GWpop4}, as well as the elements that
massive stars return to their galaxies \citep{eggenberger_andersen:25}. The natural next
question is what these events look like, and how they can be told apart from ordinary
supernovae.

Searches for BH formation have primarily targeted failed supernovae, in which the shock is
never revived and the star collapses to a BH \citep{burrows:88,oconnor:11}, by monitoring
nearby galaxies for massive stars that vanish without a bright explosion
\citep{kochanek:08,gerke:15,reynolds:15,adams:17,basinger:21,neustadt:21,de:24}. Only a few
candidates have been found, which suggests that such events are rare \citep{byrne:22}. A BHSN,
in contrast, forms a BH and still explodes with varying degrees of energy, so it would appear as
some kind of supernova rather than as a vanishing star.

There is indirect evidence that some BHs do form in explosions.
The companion stars of several BH X-ray binaries carry an excess of elements that they
likely captured from the ejecta of the supernova that formed the BH \citep{israelian:99,gonzalezhernandez:04,
gonzalezhernandez:08a,gonzalezhernandez:08b,gonzalezhernandez:11}, and an X-ray shell around
the microquasar SS~433 points to a supernova 20--30\,kyr ago, with a suggested progenitor mass
above $25\,M_\odot$ \citep{chi:24}.

Since the light of a BHSN may or may not carry an obvious trace of the BH at its centre,
identifying BHSNe calls for predictions of every messenger they emit.
Neutrinos and GWs are emitted from the PNS itself.
For a Galactic event, current and planned detectors such as IceCube, Hyper-Kamiokande and DUNE
would record thousands to millions of neutrino events
\citep{icecube:11sn,hyperkamiokande:11,scholberg:12,mirizzi:16,snatdune}, and the abrupt end
of the signal would mark the moment of BH formation \citep{burrows:88,sumiyoshi:07,fischer:09a,walk:20,gullin:22,rahman:22,sykes:25}. Variations in the neutrino signal trace the varying accretion flow
\citep{lund:10,tamborra:13,walk:20,eggenberger_andersen:25}. On a faster timescale, \citet{westernacher:19} showed
that an oscillation of the PNS shortly after bounce in a rotating collapse modulates the
neutrino emission, leaving the same mode imprinted on the neutrinos and the GWs. They estimated that IceCube could detect the modulation in the neutrino signal out to
${\sim}1$\,kpc. The GWs are
dominated by oscillations of the PNS, whose frequencies rise as it contracts and carry
information on its mass and radius
\citep{mueller:13gw,morozova:18,torresforne:19b,radice:19,vartanyan:23}. The current network of
detectors could detect these waves out to about 10\,kpc \citep{aligo:15,avirgo:15,akutsu:21,szczepanczyk:21,szczepanczyk:24},
and planned detectors such as the Einstein Telescope will reach further \citep{abac:26,giudice:26}. The light curve, in
contrast, can be observed for supernovae far beyond the Galaxy, which makes it the messenger
through which most BHSNe would be seen.

Light curves of BHSNe, however, have hardly been modelled. To our knowledge, the only
example is the study of \citet{moriya:19}, who computed light curves of the
3D BH-forming explosion of a 40\,$M_\odot$ zero-metallicity star by
\citet{chan:18}. Without additional power from accretion onto the BH, they found a faint
Type IIP supernova, with a plateau at around $-14$\,mag lasting ${\sim}40$\,d. Light curves
for a range of BHSN progenitors have not yet been presented.

In this paper, we present multimessenger signatures of the 18 BHSN models from
\citet{eggenberger_andersen:26}, simulated self-consistently in 2D axisymmetry
from core collapse to at least 5000\,s after bounce. We post-process the simulations with a nuclear
network to retrieve the composition of the ejecta, and compute the resulting light curves
with the SNEC code \citep{morozova:15}. The models up to 45\,$M_\odot$ resemble Type IIP supernovae and give
little sign of the BH, whereas the least energetic models produce
faint and very long plateaus without a radioactive tail. We also present GW signals, and for a 27\,$M_\odot$ model we identify the PNS oscillation modes behind them
with a linear perturbation analysis. Besides the quadrupolar modes that dominate the emission,
we find a radial oscillation of the PNS whose frequency turns over and falls as BH formation
approaches, and which leaves its imprint on both the GWs and the neutrinos.
Finally, we predict the neutrino signals in IceCube and a water-Cherenkov detector, and assess
at which distances the radial mode could be detected. The paper is
structured as follows. Section~\ref{sec:methods} describes the simulations and the methods
used to compute each signal. Section~\ref{sec:results} presents the GWs, the
radial mode of the PNS, the neutrino signals, and the light curves.
Section~\ref{sec:discussion} discusses the mode frequency at BH formation, and
Section~\ref{sec:conclusions} summarises our conclusions.

\section{Methods}
\label{sec:methods}

\subsection{Simulations}

The FLASH simulation setup is described in detail in \citet{eggenberger_andersen:26}. In
brief, we use FLASH (v4) \citep{fryxell:00, dubey:09} in 2D axisymmetry with an effective
general relativistic gravitational potential \citep{marek:06}, the SFHo nuclear EOS
\citep{steiner:13a}, and energy-dependent M1 neutrino transport \citep{shibata:11,
oconnor:18} with \texttt{NuLib} opacities \citep{oconnor:15a}. With adaptive mesh refinement, the grid achieves a
finest resolution of $\sim$95--381\,m depending on the model and evolutionary stage. At BH
formation, which is marked by the moment we see the PNS physically collapse on the domain,
we apply a central excision and continue the evolution to at least 5000\,s, by which point
the explosion and remnant properties have largely asymptoted.

\begin{figure}[ht!]
    \centering
    \includegraphics[width=\columnwidth]{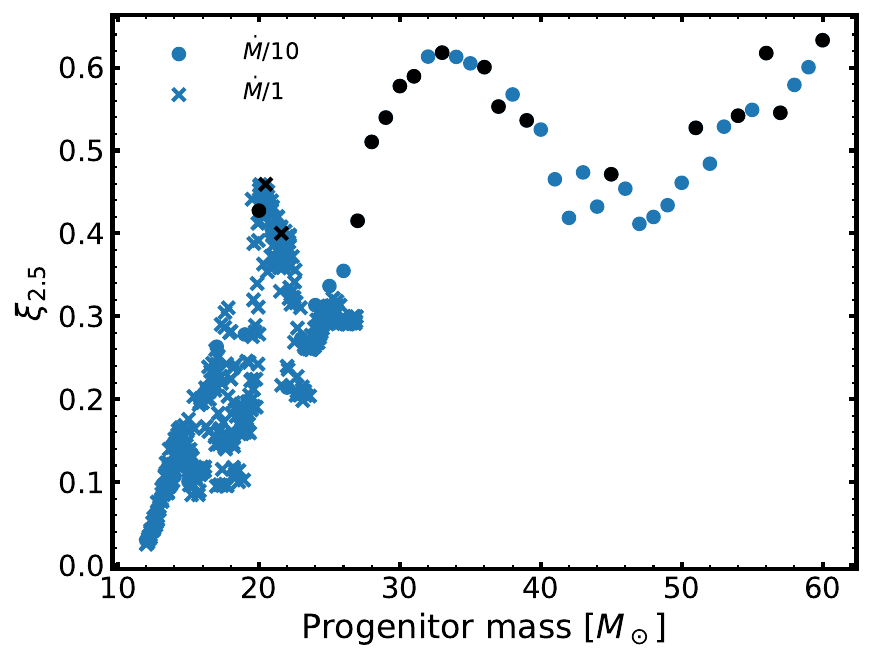}
    \caption{Compactness $\xi_{2.5}$ (Equation~\ref{eq:compactness}) versus ZAMS mass for
    the progenitor grid of \citet{sukhbold:18}, computed either with the nominal mass-loss
    rate $\dot{M}$ (crosses, $\dot{M}/1$) or with one-tenth of it (dots, $\dot{M}/10$). The
    18 BHSN models analysed in this work are drawn in black and cover $20$--$60\,M_\odot$
    and $0.40 \lesssim \xi_{2.5} \lesssim 0.63$. The other five progenitors simulated by
    \citet{eggenberger_andersen:26}, which do not end as BHSNe, are shown in blue along
    with the rest of the grid.}
    \label{fig:compactness_sample}
\end{figure}

The simulation suite of \citet{eggenberger_andersen:26} comprises 23 progenitors from
\citet{sukhbold:18}. Here we analyse the 18 of these that end as BHSNe, which span ZAMS masses of $20$--$60\,M_\odot$ and compactnesses of
$0.40 \lesssim \xi_{2.5} \lesssim 0.63$, with the compactness parameter defined following
\citet{oconnor:11} as
\begin{equation}\label{eq:compactness}
\xi_{M} = \frac{M/M_\odot}{R(M_\mathrm{bary}=M)/1000\,\mathrm{km}}.
\end{equation}
Two of the 18 progenitors (20.47\,$M_\odot$ and 21.59\,$M_\odot$) were computed by
\citet{sukhbold:18} with their nominal mass-loss rate, and the other 16 with that rate
reduced by a factor of ten. Figure~\ref{fig:compactness_sample} shows where the models sit
within the full \citet{sukhbold:18} grid. In this paper we place
analytic emphasis on the 27\,$M_\odot$ model. It is representative in the sense that it
shares the overall BHSN dynamics of the other models, but is perhaps of particular interest
since it forms a BH the latest, at 4.709\,s after bounce, and is run at a resolution of
191\,m from ${\sim}0.7$\,s post-bounce onwards, which is higher than the baseline
381\,m.

\subsection{Gravitational wave extraction}
\label{sect:gw_extraction}

We extract the GW signal using the standard quadrupole approximation in the slow-motion,
weak-field formalism \citep{blanchet:90, finnevans:90}. The trace-free mass quadrupole
moment is
\begin{equation}
I_{ij} = \int d^3x\left(x_i x_j - \frac{1}{3}x^2\delta_{ij}\right)\rho(t,\mathbf{x}),
\end{equation}
where $x_i$ are Cartesian coordinates, $\delta_{ij}$ is the Kronecker delta, and $\rho$ is
the source energy density. For axisymmetric sources the only independent component is
$I_{zz}$. The first time derivative is computed analytically from the fluid velocity field
\citep{finnevans:90},
\begin{equation}
\dot{I}_{ij} = \int d^3x\left(x_i v_j + v_i x_j - \frac{2}{3}\delta_{ij}\,x_k
v_k\right)\rho(t,\mathbf{x}),
\end{equation}
where $v_i$ are the fluid velocity components. This integral is evaluated during the
simulation, at every time step. The second time derivative $\ddot{I}_{zz}$ is then obtained by numerical
differentiation in post-processing. The GW strain for an equatorial observer at distance
$D$ is \citep{thorne:80}
\begin{equation}\label{eq:gw_strain}
h_+(t) = \frac{3}{2}\frac{G}{Dc^4}\ddot{I}_{zz}.
\end{equation}
Time-frequency spectrograms are produced by applying a short-time Fourier transform (STFT)
to $h_+$ using a Hann window of width 40\,ms \citep[following][]{eggenbergerandersen:21}.

\subsection{Light curves}
\label{sect:lightcurves_methods}

Light curves are computed in three stages: trajectory tracing, nucleosynthesis, and
radiation-hydrodynamics.

\textit{Trajectory tracing and nucleosynthesis.} In \citet{eggenberger_andersen:26} we
deployed 180\,000 passive particles at BH formation for each simulation to quantify the
fraction of each mass shell that eventually escapes or enters the BH. Here, we use these
same particles for nucleosynthesis: for each particle that escapes and contributes to the
ejecta, we reconstruct its thermodynamic history before BH formation by integrating $d\vec{x}/dt = \vec{v}$
backward in time through the FLASH output files, following \citet{sieverding:23}. 
The FLASH output files are spaced 10\,ms apart, and each interval is bridged by 800
fourth-order Runge-Kutta substeps of $\sim$0.0125\,ms each. Along each trajectory we
record the matter density ($\rho$), temperature ($T$), and electron fraction ($Y_e$). We
stop the backward integration when the trajectory reaches $T = 6$\,GK or the beginning of the simulation. We validated
our trajectory cadence by comparing 30\,060 trajectories integrated through output files spaced
1\,ms apart against those spaced 10\,ms apart. ${\sim}3.9$\,\% fewer particles entering nuclear statistical equilibrium (NSE)
are identified in the coarser run, with the discrepant particles peaking at 4.5--6.0\,GK in
the coarser run. A small fraction of the particles effectively overstepping strong temperature
gradients may cause a slight underprediction of material produced via NSE, such as $^{56}$Ni.

Each trajectory is then post-processed with the nuclear reaction network SkyNet
\citep{lippuner:17b}, using a 686-species network with over 8000 reactions. Trajectories
reaching 6\,GK are initialized in NSE at the $Y_e$ of
the trajectory at that point; trajectories that remain below 6\,GK throughout are
initialized with the progenitor composition at the corresponding radius.

\textit{Radiation-hydrodynamics.} We model the supernova light curves using SNEC
\citep{morozova:15}. SNEC solves the equations of radiation-hydrodynamics in spherical
symmetry under the flux-limited diffusion approximation, evolving a one-dimensional (1D) stellar profile
forward in time and outputting the bolometric luminosity. The diffusion treatment is
adequate while the ejecta remain optically thick \citep{morozova:15},
and SNEC has been extensively used to model the photospheric evolution of Type IIP
supernovae \citep[e.g.,][]{morozova:16a, dong:21}. Radioactive heating from $^{56}$Ni
synthesized along the trajectories is included via its decay to $^{56}$Co and $^{56}$Fe. We do not extend the models to the nebular phase. We make two minor modifications to SNEC that only affect the very last epochs of the light curve and the four models without any $^{56}$Ni. These are implemented to avoid artificial re-brightenings as the light curves transition into the nebular phase. First, the photosphere is constrained to lie in shells with positive radial velocity, preventing it from jumping to one of the few mass shells near the center that have decelerated to negative velocities. Second, in SNEC's opacity module, the OPAL table opacity is capped at its minimum of ${\sim}10^{-5}\,\mathrm{cm^{2}\,g^{-1}}$ for shells with $T < 3000\,\mathrm{K}$ at $t > 250\,\mathrm{d}$ post-explosion, preventing the outer cool ejecta from becoming optically thick again due to molecular opacity.

To construct the 1D input profile, we take the FLASH output close to the final simulated
epoch, several thousand seconds after bounce. We angle-average the density, temperature,
radial velocity, and electron fraction onto 500 logarithmically-spaced shells, from the
central excision radius out to the edge of the FLASH domain at $1.024\times10^{13}$\,cm.
The BH is represented as a central point mass added to the enclosed-mass coordinate. The
FLASH domain edge reaches into the hydrogen envelope, and to complete the profile we append
the outer progenitor shells unchanged. The shock has not yet reached the domain edge at this
time, so the density, temperature, radial velocity and electron fraction join the progenitor
profile smoothly. Unlike the thermal bomb or piston usually used to launch explosions in SNEC,
no explosion energy is injected artificially. The profile already carries
the explosion from the 2D simulation, in angle-averaged form. The averaging keeps only the mean radial velocity of each shell, which lowers the explosion energy by less than 2\% in most models, by 4--7\% in the 20, 21.59, 28 and 37\,$M_\odot$ models, and by 13.8\% in the 20.47\,$M_\odot$ model, whose shock is particularly aspherical.

It remains to assign a composition to each shell. To obtain a profile that reflects how the
elements are distributed in radius, we combine the particle abundances with the density on
the FLASH grid and with the progenitor composition. The particles were deployed on a regular
grid in $\log r$ and $\cos\theta$ out to $10^{11}$\,cm, which already reaches into the base
of the hydrogen envelope. The regular spacing gives each particle a well-defined volume and
hence a well-defined mass, so at BH formation the contribution of this region to every
species in the ejecta is known exactly, including the $^{56}$Ni that powers the light
curves. Several thousand seconds later the shock has moved far into the envelope, and the
region spanned by the particles now holds both the material they track and envelope material
that lay beyond $10^{11}$\,cm and was never sampled. Simply assigning each FLASH cell the composition
of its nearest particle would therefore attribute processed composition to unprocessed
envelope material, and overstate the mass of most synthesised species.

We therefore apply the following blending method. The particle cloud is bounded by
$r_\mathrm{max}(\theta)$, obtained by fitting a Legendre polynomial to the outermost particle radii as a function of polar angle, and cells beyond
this boundary take the progenitor composition. Within the cloud, each FLASH cell first
inherits the SkyNet yields of the particle nearest it in the $(r,z)$ plane, which sets
where each species lies. Summed over the cloud, this assignment can, as mentioned, imply
more of a species than its mass at BH formation. The yield of that species is then scaled
down in every cell by the ratio of the two, so that the BH-formation masses act as an upper
limit. The
remaining mass fraction in each cell is filled with the local progenitor composition, which
represents the unsampled envelope material that has entered the cloud. The cell
compositions are finally mass-weighted onto the 500 radial shells and renormalised to unit
mass fraction with $^{56}$Ni held fixed.
Because the outermost particles lie in the hydrogen envelope, where the mass fractions are
constant with radius, the handover across $r_\mathrm{max}(\theta)$ is smooth. In
\citet{eggenberger_andersen:25} we reported the presence of ``fossil'' elements in the
progenitor data. We account for this here by carrying the progenitor's tabulated
$^{56}$Ni as $^{56}$Fe, so that all radioactive $^{56}$Ni comes from SkyNet.

While this procedure is designed to reproduce the mass of each explosively synthesised
species and to account for its mixing with envelope material, the resulting light curves
remain an approximation to those that multidimensional hydrodynamics carried through to
shock breakout and beyond would yield.

\subsection{Neutrino detector signal predictions}
\label{sect:nu_detectability}

We predict detector light curves from the simulations by converting the simulated
$\nu_e$, $\bar\nu_e$, and $\nu_x$ luminosities and mean and root-mean-square (rms)
energies into detector event rates using SNEWPY \citep{baxter:21, baxter:22} and SNOwGLoBES
\citep{snowglobes:21}. At each timestep the mean and rms energy are converted
into a pinch parameter for an Analytic3Species pinched-Gamma spectral model
\citep{keil:03} via $\alpha = (2-r)/(r-1)$ with $r=(E_\mathrm{rms}/E_\mathrm{ave})^2$,
restricted to $0.5\le\alpha\le10$, and the
unoscillated neutrino flux is propagated to a fiducial distance
of 10\,kpc before being folded with each detector's channel-by-channel cross sections,
energy-smearing matrix, and efficiency.

We predict event rates for IceCube and for a 100\,kt water-Cherenkov detector, about half the
fiducial mass of Hyper-Kamiokande \citep{hyperkamiokande:18}. Adiabatic Mikheyev--Smirnov--Wolfenstein (MSW) conversion \citep{wolfenstein:78,mikheyev:85} would change the predicted water-Cherenkov counts by at
most 6 per cent for the normal mass ordering and by 3 to 26 per cent for the inverted mass
ordering, smaller than the factor of three spread in total counts between models.
Unlike IceCube, a water-Cherenkov detector individually reconstructs each interaction, so
SNOwGLoBES's predicted ``interaction events'' directly correspond to real, countable
detector events with no unit ambiguity. We assume no instrumental background for the
water-Cherenkov detector. \citet{nakanishi:26} report a Super-Kamiokande background rate of
$8.2\times10^{-3}\,\mathrm{s}^{-1}$ for events above 5\,MeV, which, scaled to a 100\,kt
detector, is negligible next to the
$\sim10^2$--$10^3$ predicted signal counts per 20\,ms bin at 10\,kpc. This is in sharp
contrast to IceCube, where supernova neutrinos are too low in energy to be detected as
individual events. A burst is instead seen as a collective rise in the photomultiplier hit
rates of all sensors \citep{icecube:11sn}, so the instrumental dark noise is counted
together with the signal. IceCube has no fiducial volume. Its energy- and channel-dependent
effective mass is encoded in the SNOwGLoBES \texttt{icecube} configuration as a reference
mass of 51.6\,Mton multiplied by efficiency tables, and amounts to $\approx2$--$3$\,Mton
for typical supernova spectra. We sum the weighted, smeared event rate over all
interaction channels the configuration provides (inverse beta decay,
electron elastic scattering for all six neutrino/antineutrino flavors, and
charged/neutral-current scattering off $^{16}$O). SNOwGLoBES computes the signal only, so
IceCube's instrumental dark-noise background is added separately: we adopt the standard-DOM
noise rate of 285\,Hz tabulated by \citet{beise:25} for all 5160 sensors, giving a constant
$R_\mathrm{bg}\approx1.47$\,MHz. Where noisy realizations are shown, the counts in each
time bin are a single Poisson draw with mean equal to the predicted
signal plus, for IceCube, the instrumental background in that bin. These predicted event
rates are the detector light curves presented in Section~\ref{sec:neutrinos}.

\section{Results}
\label{sec:results}

\begin{figure*}[ht!]
    \centering
    \includegraphics[width=\linewidth]{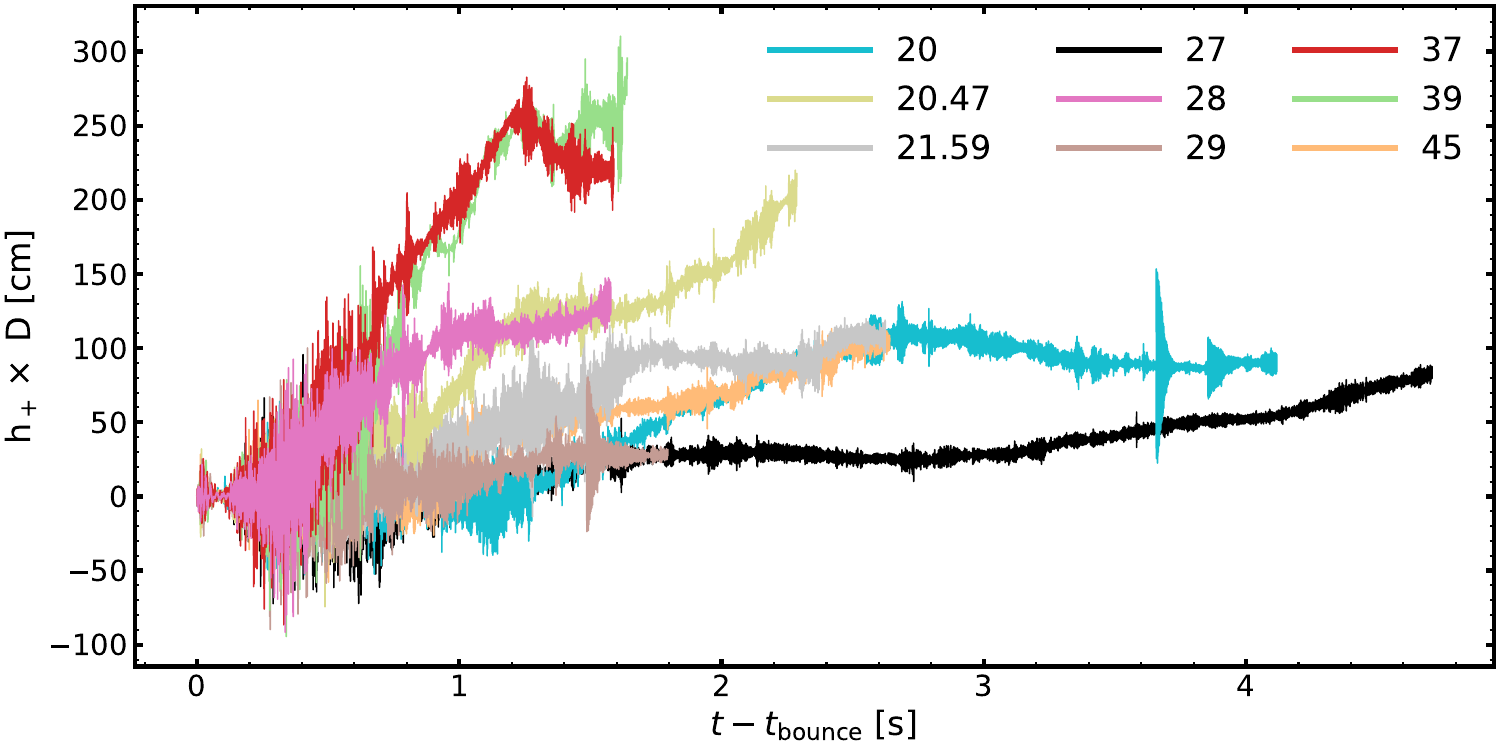}
    \caption{GW strain multiplied by the source distance,
    $h_{+}\times D$, for the nine longest-running simulations, as seen by an observer in
    the equatorial plane. All of these models are exploding, reach BH formation at the end
    of the signal, and eventually culminate in successful supernovae, whose light curves
    are shown in Figure~\ref{fig:light_curves}. The slowly growing offset present in every
    model is the GW memory produced by the prolate asymmetry of the explosion,
    and is largest in the most energetic models, the 37\,$M_\odot$ and the 39\,$M_\odot$ models.}
    \label{fig:gw_strain}
\end{figure*}

\begin{figure*}[ht!]
    \centering
    \includegraphics[width=\linewidth]{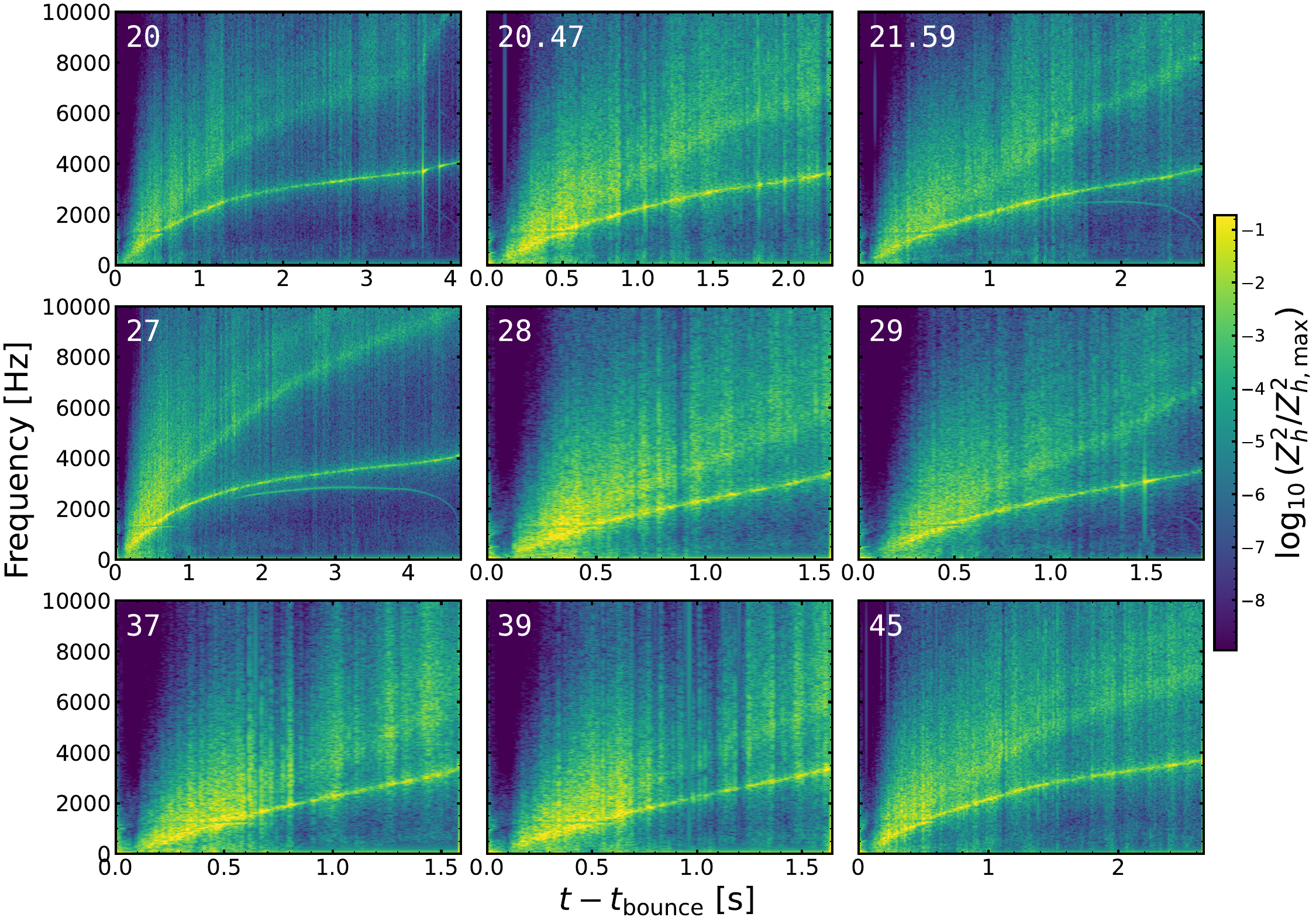}
    \caption{GW strain spectrograms (0--10\,kHz) for the nine longest-running simulations.
    Each panel is normalised to the peak power above 100\,Hz.}
    \label{fig:gw_strain_spec_10k}
\end{figure*}

\begin{figure*}[ht!]
    \centering
    \includegraphics[width=\linewidth]{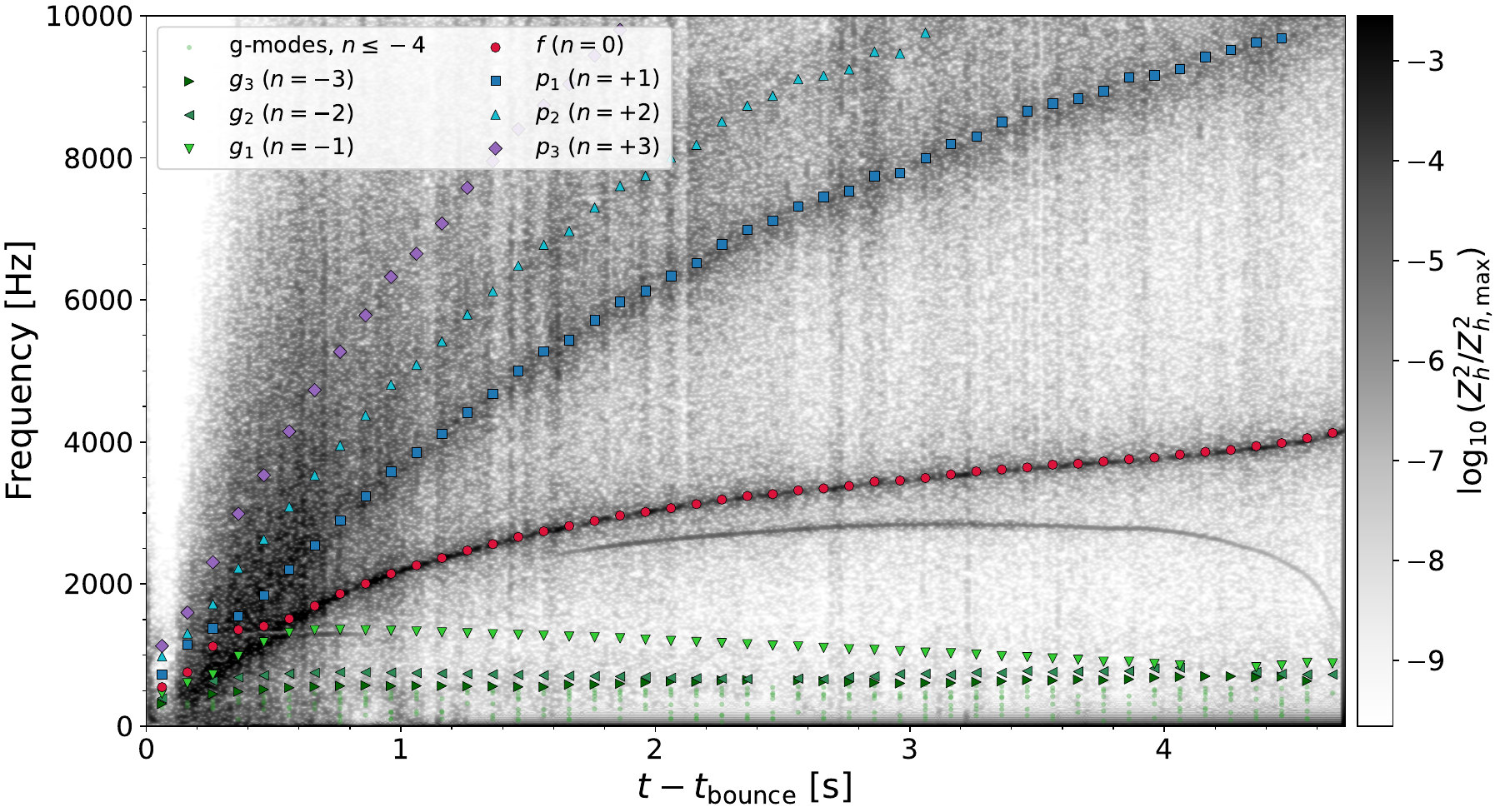}
    \caption{Quadrupolar ($\ell=2$) eigenmodes of the 27\,$M_\odot$ model, overlaid on its
    GW strain spectrogram. Eigenfrequencies and eigenfunctions are obtained
    from a linear perturbation analysis of the angle-averaged background of each snapshot,
    carried out for the full fourth-order non-radial system in which the perturbed
    gravitational potential is retained as an independent variable rather than being dropped
    in the Cowling approximation. Modes are classified with the
    Eckart--Scuflaire--Osaki scheme \citep{eckart:60,scuflaire:74,osaki:75}, following
    \citet[their \S3.3]{torresforne:19}, which
    assigns the order $n = n_{p} - n_{g}$ by counting the zero crossings of the radial
    displacement $\xi_{r}$ with a sign set by the sense in which the $(\xi_{r},\xi_{h})$
    trajectory winds about the origin, so that both displacement components enter. Here
    $n>0$ denotes a p-mode, $n<0$ a g-mode, and $n=0$ the fundamental. The dominant
    rising ridge is traced by the $n=-1$ g-mode ($g_{1}$) below the power gap and by the
    $n=0$ f-mode above it, and the overtones above the f-mode by the $n=+1,+2,+3$ p-modes.}
    \label{fig:sim27_l2_modes}
\end{figure*}

\begin{figure*}[ht!]
    \centering
    \includegraphics[width=\linewidth]{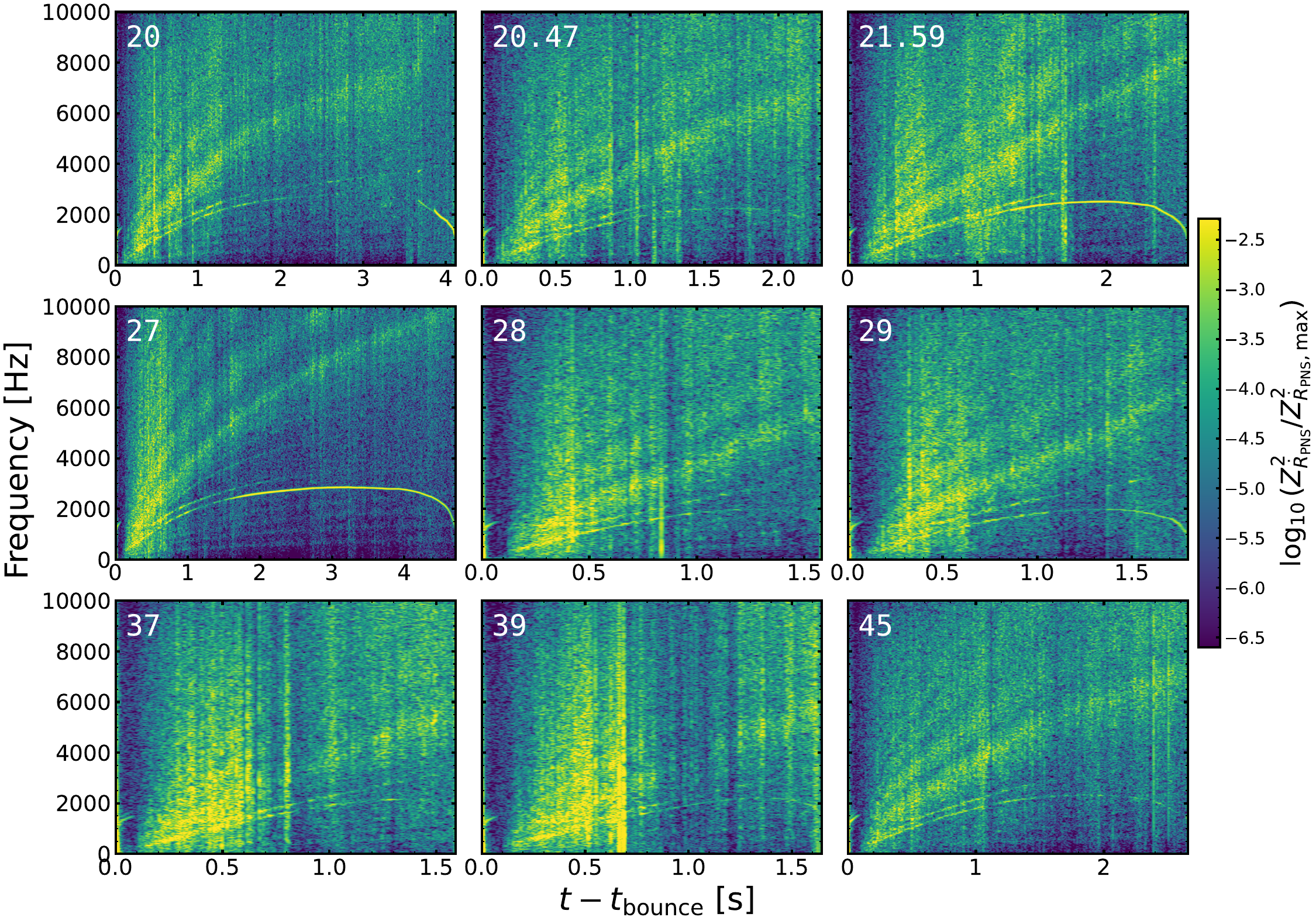}
    \caption{Spectrograms of the PNS radius (0--10\,kHz) for the nine longest-running
    simulations. Each panel shows the STFT power of $\dot{R}_\mathrm{PNS}$, where
    $R_\mathrm{PNS}$ is the PNS radius at $\rho = 10^{11}\,\mathrm{g\,cm^{-3}}$
    (Section~\ref{sec:gw}). Panels are normalised to the
    peak power above 100\,Hz, excluding the final 100\,ms of the simulation. More modes are
    imprinted here than in the strain, since only quadrupolar motion radiates
    gravitationally.}
    \label{fig:pns_radius_spec_10k}
\end{figure*}

\begin{figure*}[ht!]
    \centering
    \includegraphics[width=\linewidth]{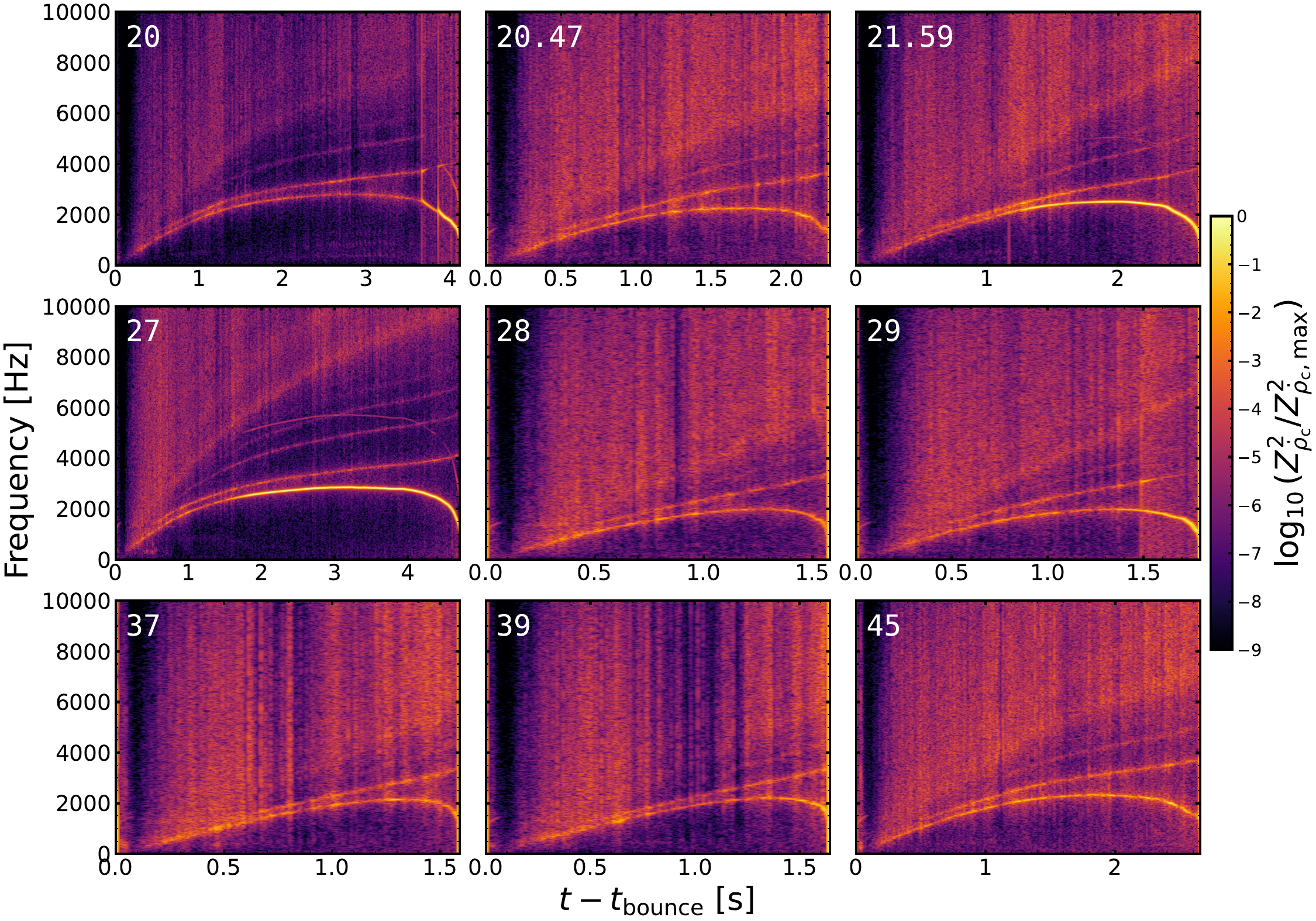}
    \caption{Spectrograms of the central density (0--10\,kHz) for the nine longest-running
    simulations. Each panel shows the STFT power of $\dot{\rho}_\mathrm{c}$, normalised to its
    own peak. The most distinct modes seen in the PNS radius spectrogram also appear here,
    indicating that these oscillations are a global feature of the PNS.}
    \label{fig:rhoc_spec_10k}
\end{figure*}

We remind the reader that the models whose multimessenger signals are calculated and
analysed here are from \citet{eggenberger_andersen:26}, where the explosion- and BH
formation dynamics are described in full. Here, we focus on the models that fall into the BHSN category, events where the BH forms shortly after shock revival due to
continued infall onto the PNS during core collapse. Of the 23 progenitors evolved, 18
produce such outcomes, with BH formation taking place between ${\sim}0.75$ and
${\sim}4.7$\,s after bounce and final BH gravitational masses spanning ${\sim}3$ to
${\sim}26\,M_\odot$. These models terminate as successful supernovae with a large degree
of variation in explosion energy, spanning more than two orders of magnitude from
${\sim}2\times10^{49}$ to ${\sim}3\times10^{51}$\,erg.

\subsection{Gravitational waves}
\label{sec:gw}

GW predictions extending beyond roughly a second of post-bounce evolution
remain scarce due to computational cost or scientific scope. Of the 18 models evolved here
we therefore concentrate on the 9 that run longest, each followed through to BH formation
between $1.6$ and $4.7$\,s after bounce. Their strain, for an observer in the
equatorial plane, is shown in Figure~\ref{fig:gw_strain}. In every model a stochastic,
high-frequency component is superposed on a slowly growing offset, which is the
GW memory \citep{braginskii:87,yakunin:15,richardson:22,choi:25} produced by
the prolate asymmetry of the explosion. The offset is largest in the two most energetic
models, 37 and 39\,$M_\odot$. The high-frequency component, measured about the memory
offset, is strongest within the first second after bounce and weakens thereafter. It never
dies out, however. In the final stretch before BH formation its amplitude is still a tenth
to a few tenths of its peak, sustained by the accretion onto the PNS that continues until
the BH forms. The abrupt increase in amplitude at ${\simeq}3.7$\,s after bounce in the
20\,$M_\odot$ model is a numerical transient artefact, discussed in
\citet{eggenberger_andersen:26}.

The corresponding strain spectrograms are shown in
Figure~\ref{fig:gw_strain_spec_10k}. The frequency axis extends up to 10\,kHz, which is
unusually high, since the PNS oscillation frequencies span a large range between bounce
and BH formation. The oscillation mode corresponding to the peak frequency has received
considerable attention in recent years
\citep{murphy:09,mueller:13gw,yakunin:15,andresen:16,kuroda:16b,morozova:18,%
oconnor:18c,torresforne:19,radice:19,westernacher:19,pajkos:19,%
mezzacappa:20,eggenbergerandersen:21,powell:21,vartanyan:23}. Here, the dominant mode rises
monotonically from ${\sim}100$\,Hz to ${\sim}3300$--$4100$\,Hz at BH formation in the
models shown, and to ${\sim}2300$--$4100$\,Hz across all 18, the lower values belonging to
models that collapse earlier and therefore with a less compact PNS. Above the dominant
mode, overtones are also visible, comparable to the attributed $\ell=2$, $n=1$ p-mode in a
few of the models of \citet{vartanyan:23}. For the 27\,$M_\odot$ model we verify these
identifications directly by performing a linear perturbation analysis of the angle-averaged
background of each snapshot and classifying the resulting eigenmodes with the
Eckart--Scuflaire--Osaki scheme \citep{eckart:60,scuflaire:74,osaki:75}, following
\citet{torresforne:19}. For the perturbation analysis, we follow the practical
implementation in \citet{zha:24} and \citet{andresen:26}, which in turn follows
\citet{westernacher:20}. As shown in Figure~\ref{fig:sim27_l2_modes}, the dominant ridge is
traced by the $g_{1}$ mode below the power gap
\citep{morozova:18,eggenbergerandersen:21,vartanyan:23,zha:24,andresen:26}, which coincides with an
avoided crossing \citep{torresforne:18,sotani:20}, and by the fundamental ($n=0$) mode
above it. Above the f-mode are three p-modes with an increasing number of nodes, which show
up as broader features in this spectrogram and in those that follow.
Below the dominant mode is another, appearing
most strongly in the 21.59\,$M_\odot$ and 27\,$M_\odot$ models, whose frequency turns over
and declines steeply as BH formation is approached. We return to a closer investigation into this
mode in Section~\ref{sec:l0mode}, and proceed to look at the oscillations in the PNS more
holistically.

Applying the analogous STFT methodology to the time-differentiated
PNS radius $\dot{R}_\mathrm{PNS}$ and central density $\dot{\rho}_\mathrm{c}$, we retrieve their
spectrograms in Figures~\ref{fig:pns_radius_spec_10k} and \ref{fig:rhoc_spec_10k}.
Transforming the time derivative of each quantity effectively filters out the
low-frequency components coming from the secular contraction of the PNS. We take the
PNS radius as $R_\mathrm{PNS}=3\langle r\rangle/2$, where $\langle r\rangle$ is the mean
spherical radius of the zones with $\rho > 10^{11}\,\mathrm{g\,cm^{-3}}$. The factor $3/2$
arises because the zones fill a half-disc in the meridional plane, over which $\langle r\rangle=2R_\mathrm{PNS}/3$. The central density,
$\rho_\mathrm{c}$, is the maximum density on the grid. The modes seen in the
GW spectrogram are seen in both the PNS radius and the central density. In
fact, a plethora of modes are imprinted in both quantities, beyond those visible in the
strain. This is natural, since GW emission
requires a non-vanishing second time derivative of the mass quadrupole moment
(Equation~\ref{eq:gw_strain}), and not all modes of the PNS are quadrupolar in nature.
What is striking, however, is that perturbations on many different timescales demonstrably
propagate from the surface to the innermost PNS core, and back. This requires the mode
eigenfunctions to retain appreciable amplitude across both convectively stable and unstable
regions, rather than being trapped within either, so that the signature appears at both
ends.

\subsection{A radial ($\ell=0$) oscillation of the proto-neutron star}
\label{sec:l0mode}

Among the ridges common to the radius and density spectrograms, one behaves
unlike the rest. Whereas for most modes the frequency increases monotonically as
the PNS compactifies, this one reaches a maximum frequency and then declines
towards BH formation. It is present in all 18 models, including the nine of
Figures~\ref{fig:pns_radius_spec_10k} and \ref{fig:rhoc_spec_10k}, and reaches
its maximum of ${\simeq}1200$--2860\,Hz at roughly 60--85\% of the time to BH
formation, with higher maxima in the models that collapse later. Early on, its frequency lies just below that of the quadrupolar mode
responsible for the main GW emission, by a few hundred Hz, and the two
imprint on $\rho_\mathrm{c}$ and $R_\mathrm{PNS}$ with comparable strength. As
BH formation is approached the quadrupolar mode keeps rising, while this one
turns over and declines at an accelerating rate, heading towards zero
frequency at BH formation. In the 21.59 and 27\,$M_\odot$ models the mode
develops particularly strongly from about 1.5\,s after bounce, and in these
models even its second harmonic is visible in the density spectrogram, locked
in frequency and phase to twice the mode frequency
(Figure~\ref{fig:rhoc_spec_10k}).

In the 27\,$M_\odot$ model its frequency rises to a maximum of
$\simeq2860$\,Hz near 3.1\,s and falls thereafter, gradually at first and then
steeply, reaching $\simeq1980$\,Hz at 4.6\,s and $\simeq1670$\,Hz at 4.65\,s
(Figure~\ref{fig:sim27_three_panel}). Followed cycle by cycle, it is still
$\simeq1100$\,Hz 5\,ms before BH formation at 4.709\,s, after which the
collapse sets in within about one oscillation period. We identify
this mode as the fundamental radial ($\ell=0$, $n=0$) mode of the PNS, where
$n$ counts the nodes of the radial displacement, and its decline in frequency
as the expected softening of a radial mode near the maximum mass, at which a
compression strengthens gravity as much as the pressure that resists it. Our
simulations include this strengthening through a general-relativistic
effective potential, but a Newtonian perturbation analysis of the same
background does not. In the rest of this section we use the 27\,$M_\odot$ model to lay out the
detailed reasoning behind this identification. We reiterate that this model is run at a resolution of
191\,m from ${\sim}0.7$\,s after bounce, twice as fine as the baseline 381\,m. We also note that the mode
is seen in the central density of the BH-forming 3D model presented briefly in
\citet{eggenberger_andersen:26} and in more detail in \citet{kovalenko:26}.

\textit{Central density and radius coherence.} We treat $R_\mathrm{PNS}$ as the radius
$R$ of the PNS surface, which a radial displacement $\xi_{r}$ moves by
$\xi_{r}(R)$. To relate the central density $\rho_\mathrm{c}$ to the
displacement, we use the linearised continuity
equation, which for radial motion gives the Lagrangian fractional density
perturbation \citep[e.g.][]{cox:68,unno:89}
\begin{equation}
    \frac{\Delta\rho}{\rho}
    = -\frac{1}{r^{2}}\frac{\partial}{\partial r}\left(r^{2}\xi_{r}\right)
    = -3\zeta - r\,\frac{\partial\zeta}{\partial r},
    \label{eq:continuity}
\end{equation}
where $\zeta\equiv\xi_{r}/r$. For the density to stay finite at the centre,
$\xi_{r}$ must vanish linearly there, so that
$\zeta(0)\equiv\lim_{r\to0}\xi_{r}/r$ is finite, and the gradient term must also
vanish at $r=0$. The two diagnostics therefore measure the displacement at the centre
and at the surface,
\begin{equation}
    \frac{\Delta\rho_\mathrm{c}}{\rho_\mathrm{c}} = -3\,\zeta(0) ,
    \qquad
    \frac{\Delta R_\mathrm{PNS}}{R_\mathrm{PNS}} = \zeta(R) .
    \label{eq:rhoc_zeta}
\end{equation}
Equation~\eqref{eq:rhoc_zeta} means that for a purely homologous mode
($\zeta$ constant) the fractional change of the central density is three times
that of the radius and opposite in sign,
$\Delta\rho_\mathrm{c}/\rho_\mathrm{c}=-3\,\Delta R_\mathrm{PNS}/R_\mathrm{PNS}$.
Even if the mode is not homologous, a mode without a node requires $\zeta$ to
have one sign throughout, so an inward displacement raises $\rho_\mathrm{c}$
while it shrinks $R_\mathrm{PNS}$, and the two oscillate coherently and in
antiphase.

We compare $\rho_\mathrm{c}$ and $R_\mathrm{PNS}$ through their
magnitude-squared coherence. Within each of four consecutive 0.5\,s windows
covering 2.6--4.6\,s, we split each signal into 11 segments of 80\,ms that
overlap by half and Fourier transform each segment, giving $X(f)$ for $x=R_\mathrm{PNS}$ and $Y(f)$ for
$y=\rho_\mathrm{c}$. Averaging
over the segments (Welch's method) gives the power spectra
$S_{xx}=\langle|X|^{2}\rangle$ and $S_{yy}=\langle|Y|^{2}\rangle$ and the
cross-spectrum $S_{xy}=\langle XY^{*}\rangle$, from which
\begin{equation}
    \gamma^{2}(f)=\frac{|S_{xy}(f)|^{2}}{S_{xx}(f)\,S_{yy}(f)} .
    \label{eq:coherence}
\end{equation}
If, at $f$, the ratio of the two amplitudes and their phase difference are the
same in every segment, as for two views of one coherent oscillation, the contributions
of the segments to $S_{xy}$ add up, giving $\gamma^{2}=1$. If the phase
difference wanders, they cancel and $\gamma^{2}$ falls towards zero. The phase of $S_{xy}$ is the mean
phase difference, $180^{\circ}$ for signals in antiphase. Because the line
drifts, we evaluate each segment at the line's frequency at that time. In all
four windows, and hence through the turnover and decline, the two signals reach
$\gamma^{2}=0.99$--$1.00$ at the mode frequency and are antiphase to within
$1.5^{\circ}$, as predicted.

\textit{Radial order.} Between 1.75 and 4.6\,s the amplitude of
$\Delta\rho_\mathrm{c}/\rho_\mathrm{c}$ rises from 1.9 to 4.2 times that of
$\Delta R_\mathrm{PNS}/R_\mathrm{PNS}$, passing at ${\simeq}3.3$\,s the value
of 3 that Eq.~\eqref{eq:rhoc_zeta} predicts for a homologous mode. This in
itself suggests a mode not far from homology, and hence one without a radial
node. Furthermore, the antiphase found above indicates either zero or an even
number of nodes. To determine which, we use the velocity field of
${\sim}30$ snapshots written while the mode is strong, between 1.76 and 4.66\,s. The
mode period (0.35\,ms) is far shorter than the interval between snapshots
(0.1\,s), but this does not matter for the spatial structure. For a mode of
angular frequency $\sigma=2\pi f$, $\xi_{r}(r,t)=\xi_{r}(r)\cos\sigma t$, the
radial velocity
\begin{equation}
    v_{r}(r,t) = -\sigma\,\xi_{r}(r)\,\sin\sigma t
    \label{eq:vr}
\end{equation}
is the shape of the mode, $\xi_{r}(r)$, multiplied by a factor,
$-\sigma\sin\sigma t$, that depends only on time and is the same at every
radius. Velocity ratios,
$v_{r}(r_{2})/v_{r}(r_{1})=\xi_{r}(r_{2})/\xi_{r}(r_{1})$, and the positions of
nodes can therefore be read from the snapshots. We bin the zones of each snapshot in radius (1\,km bins) and
polar angle $\theta$, and expand $v_{r}$ in each shell inside $R_\mathrm{PNS}$
in Legendre polynomials $P_{l}$,
\begin{equation}
    v_{r}(r,\theta)=\sum_{l=0}^{6}a_{l}(r)\,P_{l}(\cos\theta),
    \label{eq:legendre}
\end{equation}
so that $a_{0}$ is the angle-averaged radial velocity. In 28 of the 30
snapshots $a_{0}$ has no interior zero. In the other two the monopole is weak,
carrying only 12\% and 38\% of the angular power of $v_{r}$, against a median
of 82\% in the rest, and the single sign change lies in the outer layers, at
13--14\,km. This fixes $n=0$. The monopole is not the secular contraction of the PNS,
which is also radial and nodeless. $a_{0}$ changes sign from snapshot to snapshot,
as expected of an oscillation sampled at random phase, and its typical
magnitude, ${\sim}90$\,km\,s$^{-1}$, exceeds the late-time contraction speed by two
orders of magnitude.

\begin{figure}[ht!]
    \centering
    \includegraphics[width=\columnwidth]{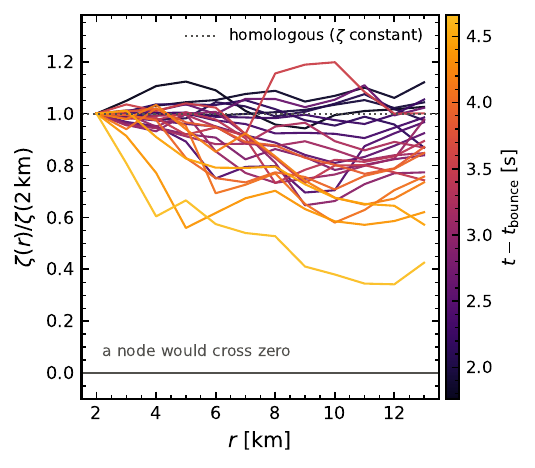}
    \caption{Radial shape of the radial mode in the 27\,$M_\odot$ model, from the
    snapshot velocity field: $\zeta=\xi_{r}/r$, obtained from the angle-averaged
    radial velocity as $a_{0}(r)/r$ and normalised at 2\,km, for the 25
    snapshots used for the shape, coloured by time. The mode is homologous
    ($\zeta$ constant) at first and becomes centrally weighted after
    ${\simeq}2.8$\,s.}
    \label{fig:l0_evidence}
\end{figure}

\textit{Mode shape and second harmonic.} Figure~\ref{fig:l0_evidence} shows the shape of
the mode, $\zeta(r)$, in the 25 snapshots in which the monopole carries more
than half of the angular power of $v_{r}$. Exchanging $v_{r}$ with $a_{0}$ in Eq.~\eqref{eq:vr} gives
$a_{0}(r)/r=-\sigma\zeta(r)\sin\sigma t$, so dividing $a_{0}(r)/r$ by its
value at 2\,km removes the unknown phase and gives
$\zeta(r)/\zeta(2\,\mathrm{km})$. Until ${\simeq}2.8$\,s
the mode is roughly homologous out to 13\,km: the median
$\xi_{r}(13\,\mathrm{km})/\xi_{r}(2\,\mathrm{km})$ is 6.52, against the
homologous value $13/2=6.50$.
Thereafter the eigenfunction becomes centrally weighted, the median
$\zeta(13\,\mathrm{km})/\zeta(2\,\mathrm{km})$ falling to 0.84, and to 0.62 in
the five snapshots after 4\,s, consistent with the increase in the fractional
amplitude ratio of $\Delta\rho_\mathrm{c}/\rho_\mathrm{c}$ compared to
$\Delta R_\mathrm{PNS}/R_\mathrm{PNS}$ mentioned above. The second harmonic (see Figure~\ref{fig:rhoc_spec_10k}, particularly the
21.59 and 27\,$M_\odot$ models) is a consequence of the same oscillation rather
than a separate mode. Moving each fluid element near the
centre from $r$ to $r(1+\zeta)$ multiplies its density by
$(1+\zeta)^{-3}=1-3\zeta+6\zeta^{2}-\dots$, so a sinusoidal $\zeta$ produces,
through the quadratic term, a density oscillation at twice the frequency, with
an amplitude relative to the fundamental of order $\zeta$, which is indeed what
is seen in the $\rho_\mathrm{c}$ signal of both the 21.59 and 27\,$M_\odot$
models, where this harmonic is clearest.

\begin{figure*}[ht!]
    \centering
    \includegraphics[width=\linewidth]{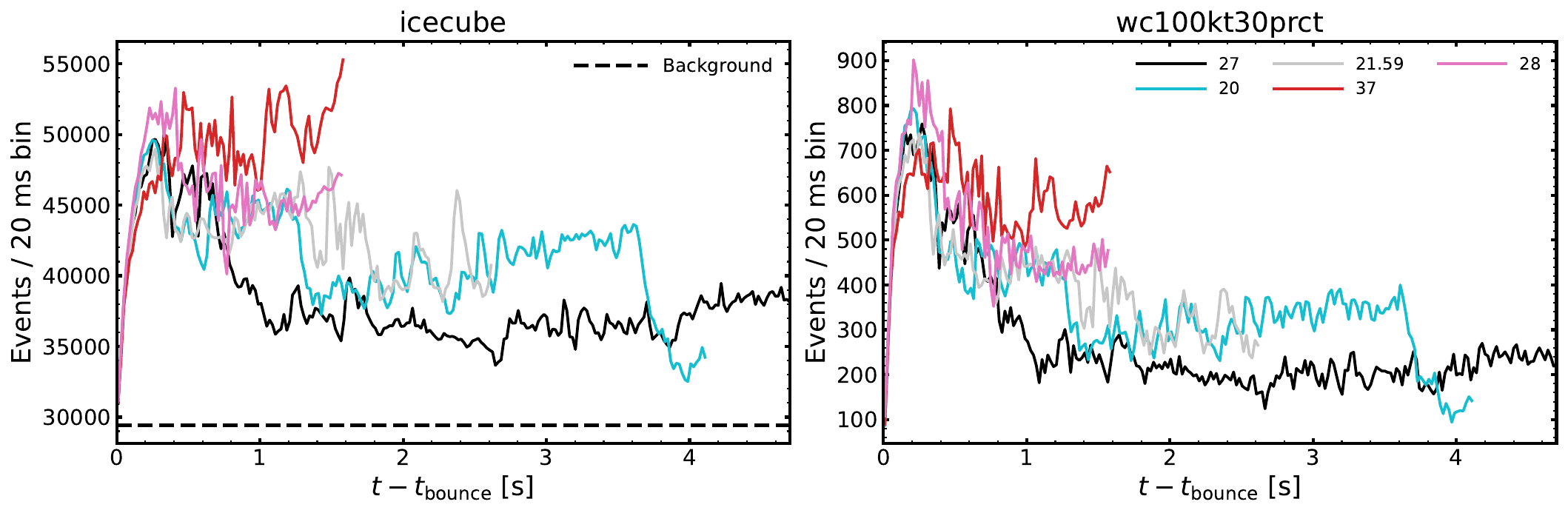}
    \caption{Predicted event rate at 10\,kpc (unoscillated) for a short selection of
    simulations, shown as one Poisson-noisy realization for IceCube (left) and a 100\,kt
    water-Cherenkov detector (right). The dashed line marks IceCube's instrumental
    background floor ($\sim$29{,}400 counts per 20\,ms bin); no background is assumed for
    the water-Cherenkov detector, whose real background rate is many orders of magnitude
    below the burst signal and therefore negligible on this timescale
    (Section~\ref{sect:nu_detectability}).}
    \label{fig:top9_lightcurves}
\end{figure*}

\textit{Why the frequency falls.} The restoring force of a radial mode is the
difference between two opposing forces that both grow under compression. Under
homologous compression with an adiabatic EOS,
$P\propto\rho^{\Gamma}$, the pressure force per unit mass scales as
$r^{2-3\Gamma}$, where $r$ is the radius of a given mass shell and $\Gamma$ the
adiabatic index, and gravity as $r^{-2}$ \citep[e.g.][]{shapteu:83}. If $\Gamma>4/3$,
pressure therefore wins and the star oscillates stably. In
general relativity pressure also gravitates, so compression strengthens
gravity further, and the critical index rises above 4/3 as the star grows more
compact, to leading post-Newtonian order
$\Gamma_\mathrm{crit}=4/3+K\,GM/Rc^{2}$ \citep{chandrasekhar:64,shapteu:83},
with $K=\mathcal{O}(1)$ set by the stellar structure. At the maximum mass
$\Gamma_\mathrm{crit}$ reaches the suitably averaged $\Gamma$ of the star,
and the restoring force, and with it the frequency, vanishes. Non-radial modes
leave the volume of the star unchanged to first order and are not destabilised
in this way, so their frequencies keep rising as the PNS compactifies. The
Tolman--Oppenheimer--Volkoff equations \citep{tolman:39,oppenheimer:39} give a
sequence of equilibrium stars whose mass rises to a maximum and then falls with
increasing central density. At the maximum,
neighbouring equilibria have the same mass, so a radial perturbation that turns
the star into its neighbour meets no restoring force. In terms of the angular
frequency $\sigma_{0}$ of the fundamental mode, this is the turning-point theorem
\citep{harrison:65,sorkin:82},
\begin{equation}
    \sigma_{0}^{2}=0
    \quad\Longleftrightarrow\quad
    \frac{\mathrm{d}M}{\mathrm{d}\rho_\mathrm{c}}=0 .
    \label{eq:turningpoint}
\end{equation}
\citet{gondek:97} give the relativistic radial pulsation equations
for hot PNS models. The same behaviour is found in
general-relativistic BH-forming models: \citet{cerda:13} identify a
component whose frequency falls to zero at BH formation as a
quasi-radial mode, and \citet{torresforne:19} confirm with space-time
perturbations that the computed $\ell=0$ frequency vanishes at the onset of
instability. \citet{sotani:21}, solving the relativistic radial perturbation
equations for PNSs in BH-forming simulations, likewise find that the fundamental
radial frequency decreases monotonically and reaches zero shortly before an apparent
horizon forms.

\textit{Why a radial mode radiates.} The mode is also visible in the
GWs (Figure~\ref{fig:sim27_three_panel}): in the 27\,$M_\odot$
model the strain at the mode frequency is fairly coherent with $\rho_\mathrm{c}$, at
$\gamma^{2}=0.88$--$0.96$, and its spectral power is at most ${\sim}7\%$ of that of
the f-mode line. A radial oscillation of a spherical star has no time-varying
quadrupole moment and does not radiate. On a deformed background, as in a
rotating star, the quasi-radial mode does carry a quadrupole moment
\citep{torresforne:19}, and at second order radial and non-radial perturbations couple
and radiate \citep{passamonti:05,passamonti:07}. Why the radial mode
drives non-radial motion at its own frequency we leave as an open question.

\subsection{Neutrinos}
\label{sec:neutrinos}

Figure~\ref{fig:top9_lightcurves} shows the predicted detector light curves (see
Section~\ref{sect:nu_detectability} for the neutrino methodology) for IceCube and a
100\,kt water-Cherenkov detector at the fiducial distance of 10\,kpc. Each curve is one Poisson-noisy
realization of the actual measurement, and we show a selection of five simulations to keep
the figure readable rather than crowding it with the full sample. The two detectors
illustrate a clear contrast. For the water-Cherenkov detector, whose real instrumental
background is negligible on the burst timescale (Section~\ref{sect:nu_detectability}),
the noisy realization closely tracks the underlying signal, and the differences in signal
shape between simulations remain clearly distinguishable.
For IceCube, whose $\sim1.47$\,MHz instrumental background is comparable to the predicted
signal for several of these models, the same relative differences across simulations are
still visible, but with a reduced margin. In both detectors, the
neutrino light curves remain detectable all the way to BH formation at 10\,kpc.

\begin{figure}[ht!]
    \centering
    \includegraphics[width=\columnwidth]{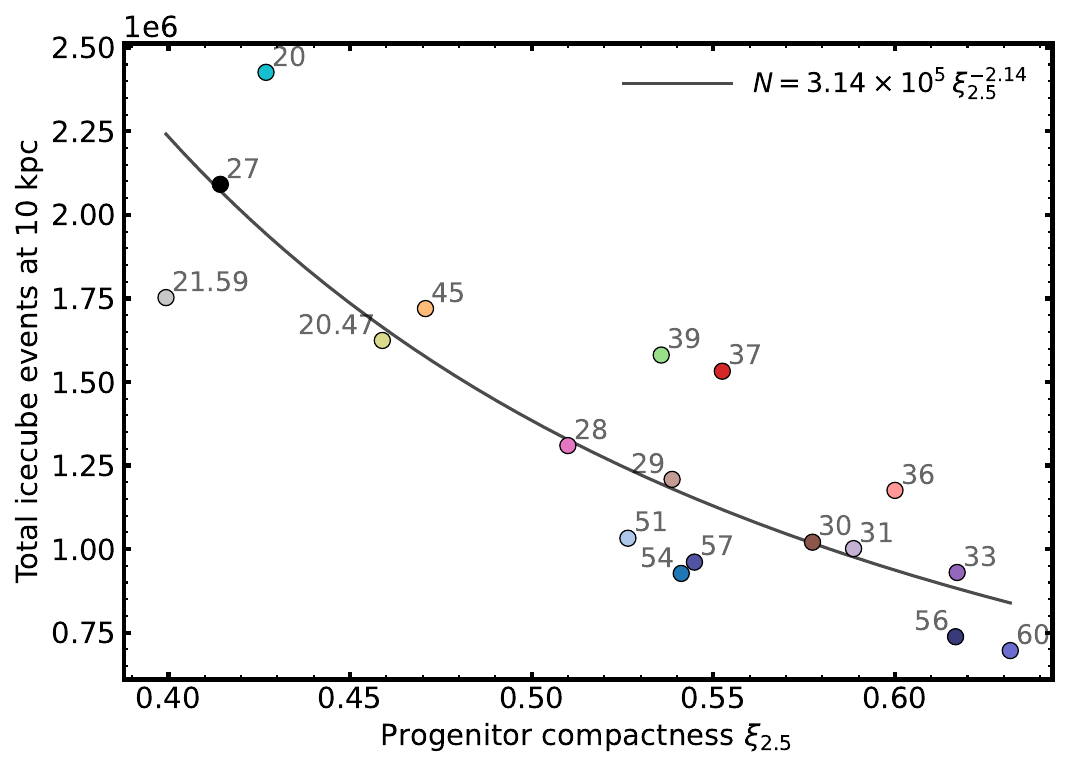}
    \caption{Total number of IceCube events predicted at the fiducial distance of 10\,kpc, integrated
    from bounce to BH formation, versus progenitor compactness $\xi_{2.5}$
    (Equation~\ref{eq:compactness}), for all 18 BHSN simulations. The solid line is the
    power-law fit of Equation~\ref{eq:n_icecube_xi}, drawn over the sampled range only.}
    \label{fig:icecube_events_compactness}
\end{figure}

\begin{figure*}[ht!]
    \centering
    \includegraphics[width=\linewidth]{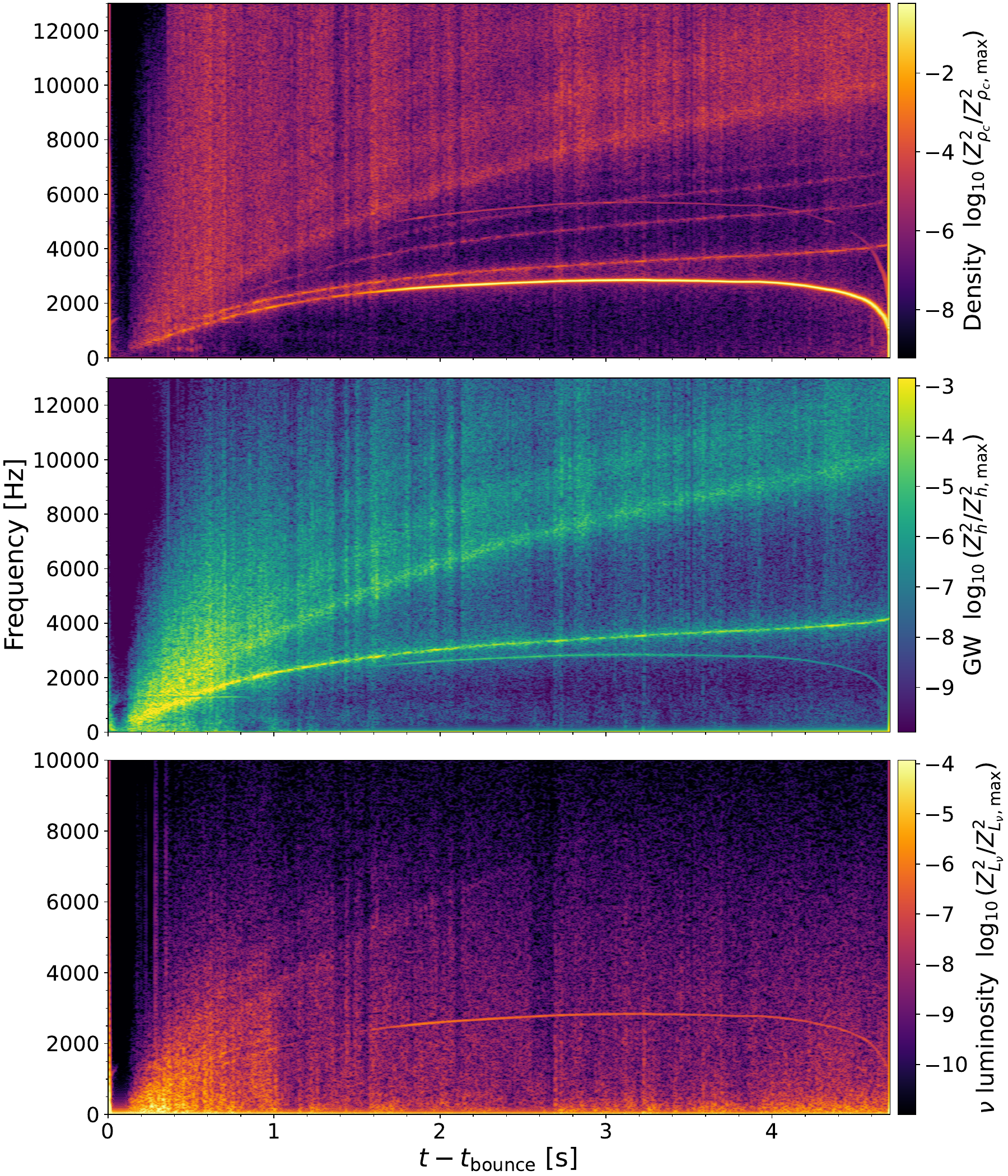}
    \caption{Central density (top, 0--13\,kHz), GW strain (middle,
    0--13\,kHz), and total $\nu_e+\bar\nu_e+\nu_x$ luminosity (bottom, 0--10\,kHz)
    spectrograms for the 27\,$M_\odot$ model, showing the same kHz-scale oscillation
    feature imprinted across all three channels. Each panel is normalized to its own
    peak power, placing the three physically distinct channels on a
    common relative scale.}
    \label{fig:sim27_three_panel}
\end{figure*}

Figure~\ref{fig:icecube_events_compactness} shows, for all 18 BHSN simulations, the
total number of IceCube events predicted at the fiducial distance of 10\,kpc, integrated from bounce
to BH formation, plotted against each progenitor's compactness
$\xi_{2.5}$ (Equation~\ref{eq:compactness}). This total decreases with $\xi_{2.5}$:
although a more compact progenitor accretes onto the PNS more rapidly,
driving a higher instantaneous neutrino luminosity
\citep{nakamura:15,summa:16,boccioli:25}, it also reaches BH formation
much sooner. These two effects compete, and over the range sampled here,
$0.40\lesssim\xi_{2.5}\lesssim0.63$, the shortening of the integration window has the
greater influence. This runs opposite to the positive correlation between compactness and
neutrino emission established for ordinary core-collapse supernovae, where the total
radiated neutrino energy increases monotonically with compactness
\citep{oconnor:13,horiuchi:17,choi:25b}. The difference is that BH formation truncates
the emission. At the fiducial distance of 10\,kpc, a power law fitted by least squares in log--log
space describes this decrease to within 17\% (rms) of the 18 models,
\begin{equation}\label{eq:n_icecube_xi}
N_\mathrm{IceCube}(\xi_{2.5}) = 3.14\times10^{5}\,\xi_{2.5}^{-2.14}.
\end{equation}
The fit should not be extrapolated beyond the sampled range, and it holds only for the SFHo
EOS, since the time of BH formation depends on the maximum PNS mass at finite temperature
\citep{schneider:20,eggenberger_andersen:25}.

The predicted event count is a noiseless expectation value that scales exactly as $1/d^2$
for a fixed source (Section~\ref{sect:nu_detectability}), so for a source at distance $d$
Equation~\ref{eq:n_icecube_xi} becomes
\begin{equation}\label{eq:n_icecube_xi_d}
N_\mathrm{IceCube}(\xi_{2.5}, d) = \frac{3.14\times10^{7}\,\xi_{2.5}^{-2.14}}
{(d/1\,\mathrm{kpc})^2}.
\end{equation}

The radial oscillations of the PNSs, seen primarily in the central density and the PNS
radius and to a smaller extent in the GWs (Section~\ref{sec:l0mode}), also
modulate the neutrino emission. We focus our analysis again on the 27\,$M_\odot$ model, in
which the radial oscillation develops particularly strongly at ${\sim}1.7$\,s
post-bounce. We compute the STFT of the total neutrino luminosity and display the
resulting spectrogram in the bottom panel of Figure~\ref{fig:sim27_three_panel}. We also
include the previously shown GW and central density spectrograms in the middle and top
panels, but on a larger frame for a close-look comparison. The most notable feature in the
neutrino spectrogram is the narrow arc that starts emerging clearly at
$t-t_\mathrm{b}\simeq1.7$\,s, concurrently with the analogous feature in the GW emission,
peaks at $\simeq2860$\,Hz near 3.1\,s, and then declines as BH formation is approached. Between ${\sim}0.8$\,s and ${\sim}1.4$\,s, the quadrupolar mode
responsible for the main GW emission, roughly 300\,Hz above the radial mode over this
interval, can be vaguely traced out in the neutrino panel. Even two of the higher-order
p-modes can be discerned in the neutrino spectrogram, though not with the same contrast as
in the central density or GW spectrograms. We report, but do not show, that in this model
the modulation is strongest in $\bar{\nu}_e$, roughly twice that in $\nu_e$ and $\nu_x$,
which are comparable. The modes are weaker in the neutrino mean energies than in the
luminosities.

\begin{figure*}[ht!]
    \centering
    \includegraphics[width=\linewidth]{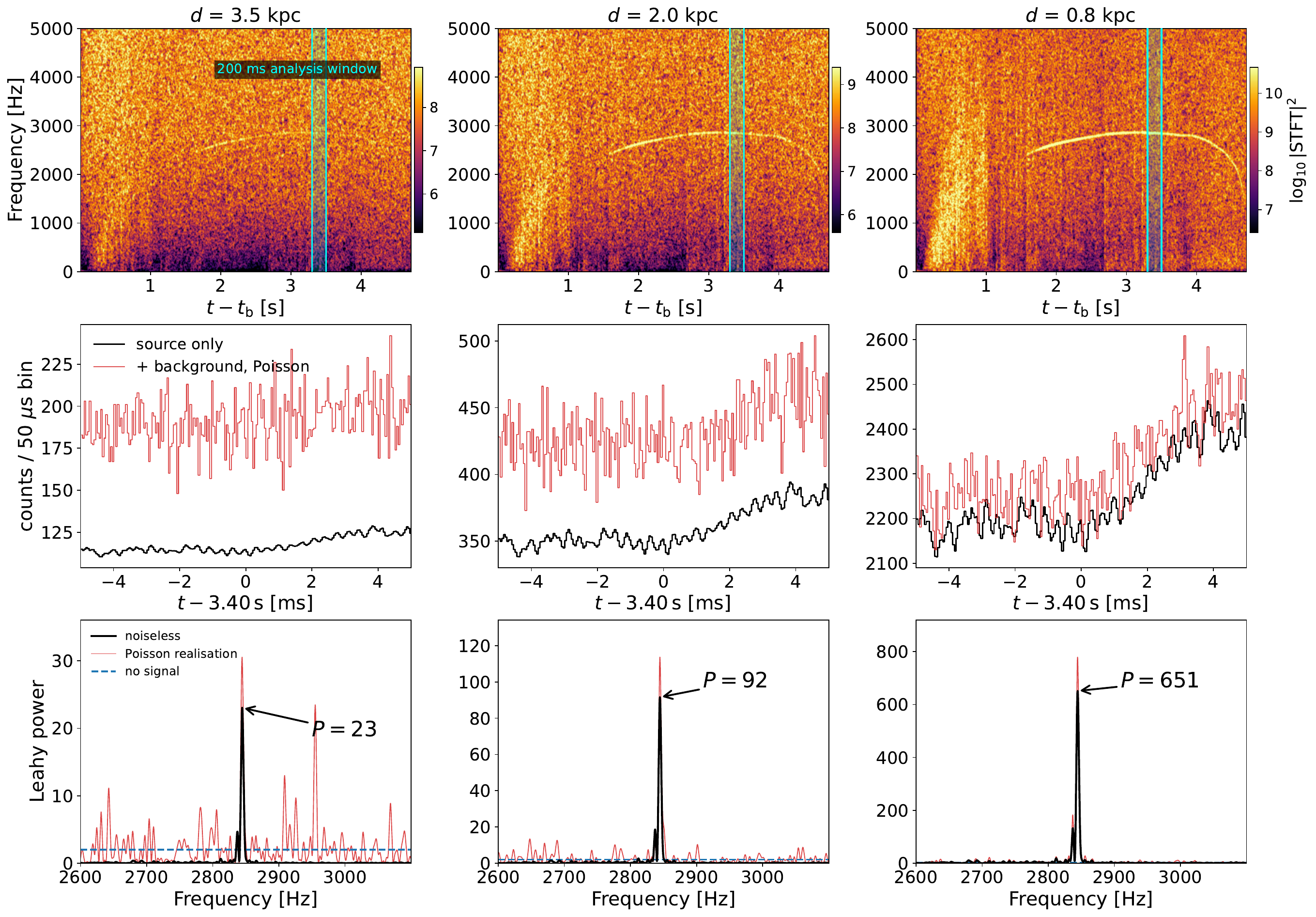}
    \caption{Predicted IceCube signal for the 27\,$M_\odot$ model, at source distances
    of $3.5$, $2.0$ and $0.8$\,kpc. \emph{Top row:} STFT of the
    time derivative of one Poisson-noisy realization of the count rate, with the
    background included. The shaded band marks a $200$\,ms window used to quantify a
    detectability. \emph{Middle row:} the count rate itself over a representative
    $10$\,ms slice of that window, as noiseless source counts alone (black) and with the
    background added and Poisson noise applied (red). The radial mode is the fast ripple
    with a period of ${\sim}0.35$\,ms, riding upon larger low-frequency variations.
    \emph{Bottom row:} the Leahy-normalised periodogram of the $200$\,ms window, for the
    noiseless (black) and noisy case (red). The dashed horizontal line (\emph{no
    signal}) is the level $\langle P\rangle=2$ expected in the absence of any signal,
    which the Leahy normalisation fixes independently of the count rate and the window
    length (Equation~\ref{eq:leahy_norm}). The mode stands at $P=23$, $92$ and $651$ at
    the three distances, against that value of two. The black curve carries no counting
    noise and so falls to zero away from the mode, whereas the realization fluctuates
    about two at every frequency. The red peak exceeding the black in this particular
    draw is ordinary scatter.}
    \label{fig:icecube_distances}
\end{figure*}

Another observational window into the oscillations of the PNS, beyond the GWs, may not
only strengthen inferences of nuclear properties but also offer complementary information,
since the neutrino emission is more sensitive to radial oscillations than the GW
emission. Therefore, we ask whether the oscillatory component in the neutrino emission,
which corresponds to the radial mode, is observationally detectable.

Figure~\ref{fig:icecube_distances} shows the predicted IceCube signal for the
27\,$M_\odot$ model at three source distances, $3.5$, $2.0$ and $0.8$\,kpc. The top row
of each panel is the STFT of the time derivative of one
Poisson-noisy realization of the count rate, with IceCube's theoretical instrumental background
included. The shaded band marks a $200$\,ms window which is later used for quantifying
the detectability of the radial mode via the neutrinos. The middle row shows the count
rate itself over a representative $10\,$ms window, in black the noiseless source counts
alone, and in red the background added and Poisson noise applied. The two are therefore
roughly offset relative to one another by the background, $73.5$ counts per $50\,\mu$s
bin at every distance. Within this window the radial mode is the fast ripple of period
${\sim}0.35$\,ms, carrying out roughly $29$ cycles across the $10\,$ms shown, and riding
upon larger low-frequency variations. Only the source distance and the noise realization
change between panels.
The count rate and the absolute size of its modulation both scale as $1/d^2$, leaving
the fractional amplitude of the source unchanged, while the instrumental background
stays fixed and the counting noise grows only as the square root of the total. The mode
therefore stands out further at each closer distance, and the three distances span the
range over which it goes from marginally to unambiguously detectable by eye. The bottom
row makes this quantitative.

\begin{figure*}[ht!]
    \centering
    \includegraphics[width=\linewidth]{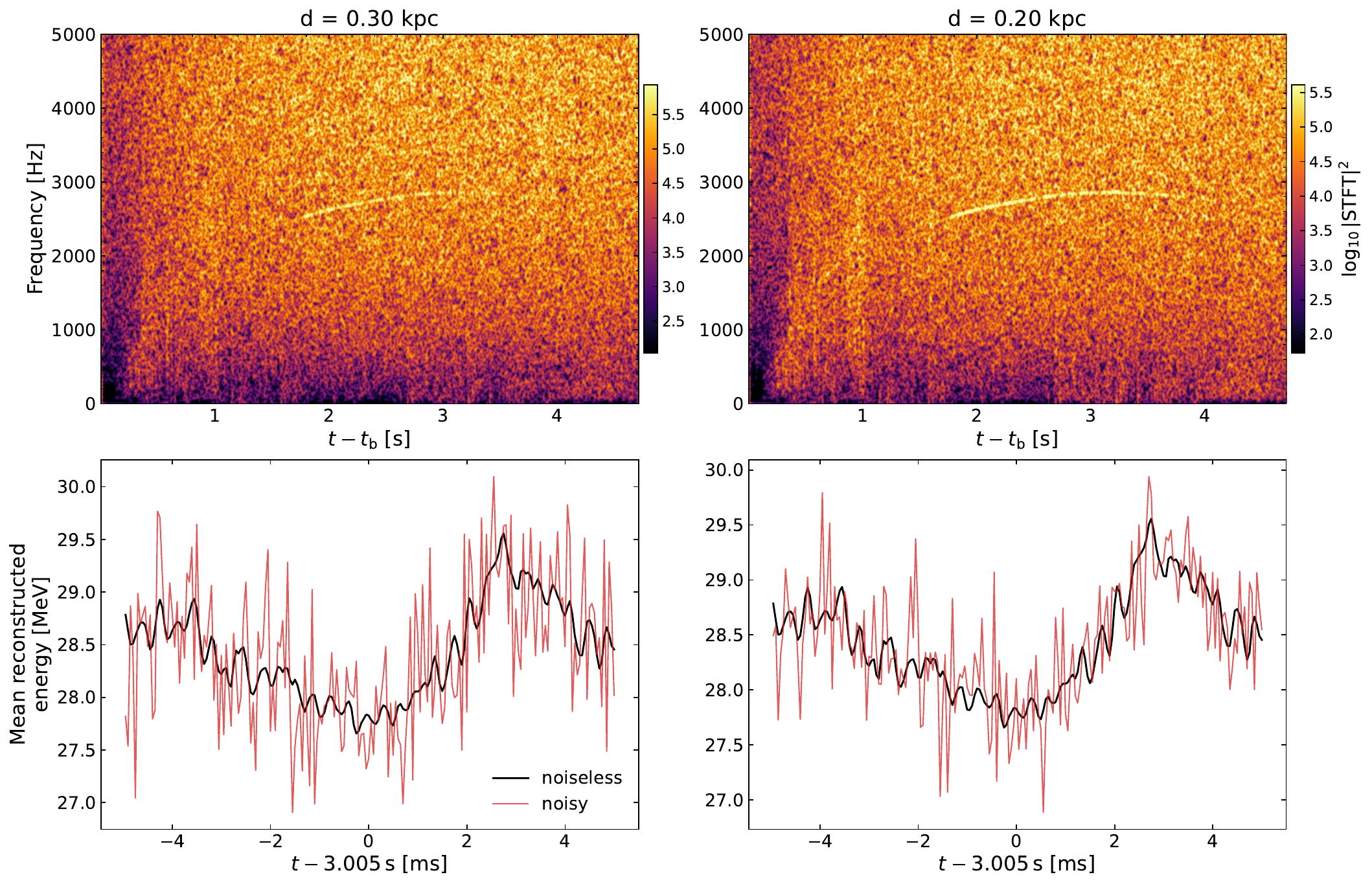}
    \caption{Predicted mean reconstructed neutrino energy in the $100$\,kt
    water-Cherenkov detector for the 27\,$M_\odot$ model, at two source distances,
    0.3\,kpc on the left and 0.2\,kpc on the right, where the mean count rate is about
    $780$ and $1750$ per 50\,$\mu$s bin respectively.
    Top row: spectrogram of one Poisson-noisy realization of the count-weighted mean
    reconstructed energy. Bottom row: the underlying noiseless (black) and noisy (red)
    mean-energy signal in a representative 10\,ms window, 3.00--3.01\,s post-bounce.
    The radial mode identified in the raw-luminosity and count-rate channels
    (Figures~\ref{fig:sim27_three_panel}, \ref{fig:icecube_distances}) is visible here
    too, though with a fractional amplitude roughly four times smaller, requiring a close
    source for recovering the imprint on the mean energy.}
    \label{fig:energy_fulltrace}
\end{figure*}

To quantify the detectability we work directly with the quantity an observer would compute.
Binning the detected counts and Fourier transforming gives a periodogram, which we
normalise following \citet{leahy:83},
\begin{equation}\label{eq:leahy_norm}
P_j = \frac{2|A_j|^2}{N_\mathrm{tot}},
\end{equation}
where $A_j$ is the discrete Fourier amplitude of the mean-subtracted counts at the $j$th
Fourier frequency and $N_\mathrm{tot}$ is the total number of counts in the window. The
advantage of this normalisation is that it fixes the noise level. Under the null hypothesis of pure
Poisson noise the power at any frequency follows a $\chi^2$ distribution with two degrees
of freedom \citep{leahy:83}, so that $\langle P\rangle = 2$ regardless
of the count rate, the bin width or the length of the window. A signal adds its own
power on top, raising the expectation above two.

The bottom row of Figure~\ref{fig:icecube_distances} shows Equation~\ref{eq:leahy_norm}
evaluated over the $200$\,ms window centred on $t-t_\mathrm{b}=3.40$\,s, for frequencies
between $2600$ and $3100$\,Hz, on both the noiseless count rate (black) and one Poisson
realization of it (red). At the mode frequency the noiseless curve gives $P=23$, $92$
and $651$ at the three distances. It is $P+2$ that should be compared with the value of
two expected in the absence of a signal, marked by the horizontal line, about which the
red signal generally scatters. Under the $\chi^2_2$ null the probability of a power
exceeding $x$ by chance is $\mathrm{e}^{-x/2}$, so at $3.5$\,kpc the expected $P+2=25$
corresponds to a single-trial false-alarm probability of $4\times10^{-6}$, or
$4.5\sigma$. At the fiducial distance of $10$\,kpc the expected signal power is $P=0.8$, which is
unlikely to be detected if only a window of the full signal is used. The detection
significance, and with it the horizon, would increase if the entire duration over which
the mode is present were leveraged, which in this case is ${\simeq}3.16$\,s, from when
the mode gets strongly excited at $t-t_\mathrm{b}\simeq1.55$\,s until BH formation. For
a sinusoidal modulation of fractional amplitude $a$ on a signal rate $R_0$, sitting on
an unmodulated background $R_\mathrm{bg}$ and observed for a duration $T$,
Equation~\ref{eq:leahy_norm} at the modulation frequency evaluates to
\begin{equation}\label{eq:leahy_power}
P = \frac{(aR_0)^2\,T}{2\,(R_0+R_\mathrm{bg})},
\end{equation}
which follows from inserting Equation~8 of \citet{leahy:83} into their Equation~1, with
the binning term set to unity. Taking a representative $a\simeq1\%$ over the full $3.16$\,s
gives $P\simeq12$ at $10$\,kpc, fifteen times the value available from a single
$200$\,ms window. This example is however an inappropriate use of
Equation~\ref{eq:leahy_power}, which is derived for a modulation at a single fixed
frequency, whereas the mode drifts. This is the very reason a $200$\,ms window was used
above. It nevertheless indicates that comparable significances should be reachable with
more sophisticated treatments \citep[see e.g.][]{lund:10,westernacher:19,lin:20,beise:25}.
Equation~\ref{eq:leahy_power} also demonstrates that the amplitude of the modulation is
important for the detectability, since it enters squared. It can be read off from the
middle row of Figure~\ref{fig:icecube_distances} as the depth of the fast ripple, and
deserves a few dedicated words.

The detected amplitude varies with epoch, and with it the power. In the 27\,$M_\odot$
model it stays below $0.5\%$ before $t-t_\mathrm{b}\approx1.7$\,s, peaks at $\approx2.1\%$ at
$t-t_\mathrm{b}\approx1.9$\,s, and then declines fairly steadily to $\approx0.7\%$ at BH
formation. The count rate itself varies by less than $30\%$ across this stretch, so it
is the amplitude, not the number of events, that primarily governs how the measured
power evolves.

This measured amplitude can be understood in terms of the modulations in the luminosity
and the mean energy of the source. IceCube detects supernova neutrinos predominantly
through inverse beta decay, so the emitted signal that matters is the $\bar\nu_e$
luminosity rather than the sum over species, and in this model it modulates about twice as
strongly as the sum does. The mean $\bar\nu_e$
energy oscillates at the same frequency and very nearly in phase with the luminosity, and
it enters the detected rate as well. A luminosity $L$ delivers $L/\langle E\rangle$
neutrinos per second. After taking into account the interaction cross section,
$\sigma_\mathrm{IBD}\propto E^2$ \citep{vogel:99}, and the linear growth with energy of the
volume of ice within which the resulting positron is seen \citep{dighe:03,icecube:11sn},
the detected rate is $R \propto L\langle E^3\rangle/\langle E\rangle$
\citep[][their Equation~1]{halzen:09}. If the spectrum holds its shape while
$\langle E\rangle$ oscillates, so that $\langle E^3\rangle \propto \langle E\rangle^3$,
which is plausible here since the ratio $\langle E^2\rangle/\langle E\rangle^2$ that fixes
the shape of the spectra of Section~\ref{sect:nu_detectability} stays constant to within
$1\%$ and modulates several times more weakly than $\langle E\rangle$ itself, the rate
becomes $R \propto L\langle E\rangle^{2}$. Writing $L = L_0(1 + a_L\sin\omega t)$ and
$\langle E\rangle = \langle E\rangle_0(1 + a_E\sin\omega t)$, with the subscript denoting
the unmodulated level, and keeping only first order terms, the two amplitudes add to the
rate as $a \simeq a_L + 2\,a_E$. At $t-t_\mathrm{b}=3.40$\,s the emitted $\bar\nu_e$
luminosity modulates by $a_L=0.82\%$ and the mean energy by $a_E=0.24\%$, predicting a
count-rate modulation of $1.31\%$, where we measure $1.18\%$. The prediction stays within
$11\%$ of the measurement at every epoch between $1.9$ and $4.3$\,s, and is systematically
a little above it. The modulation in the mean energy from the source therefore
contributes to roughly a third of the detected amplitude via the \textsc{SNOwGLoBES}
modelling.

\begin{figure*}[ht!]
    \centering
    \includegraphics[width=\linewidth]{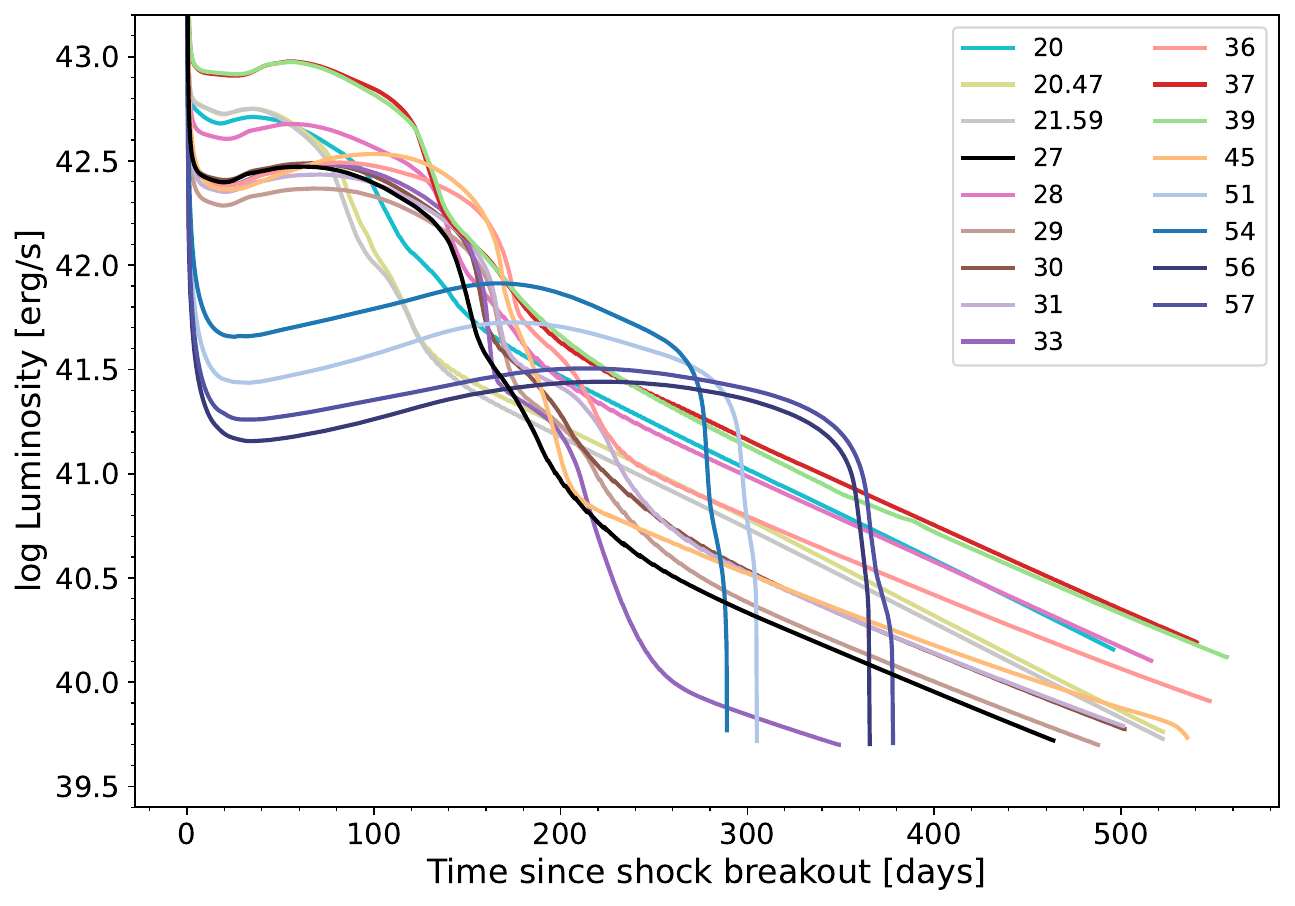}
    \caption{Bolometric light curves computed with SNEC, from shock breakout onwards. Labels give the ZAMS mass in solar masses. The models up to
    45\,$M_\odot$ show plateaus followed by tails powered by $^{56}$Co decay. The four
    models of 51\,$M_\odot$ and above have low explosion energies, so they are fainter and
    their plateaus last ${\sim}290$--$370$\,d. They eject almost no $^{56}$Ni and therefore
    show no tail.}
    \label{fig:light_curves}
\end{figure*}

For completeness, we also show that an oscillation in the mean energy is in principle
observable. The straightforward way of doing this is via a detector that, unlike IceCube,
reconstructs the energy of individual events, such as the $100$\,kt water-Cherenkov
detector considered here (the \textsc{SNOwGLoBES} \texttt{wc100kt30prct} configuration).
Figure~\ref{fig:energy_fulltrace} shows the predicted mean energy for this detector at
source distances of $0.3$ and $0.2$\,kpc. The top row is the spectrogram of one
Poisson-noisy realization, and the bottom row the underlying signal over a representative
$10$\,ms window, both without noise and with it. In the bottom row the modulation owing
to the radial mode can be seen, again riding upon larger low-frequency variations. Its
fractional amplitude at $t-t_\mathrm{b}=3.03$\,s is $0.28\%$, close to the $0.30\%$
modulation of the emitted mean energy and so a faithful tracer of it. It is, however, four
times smaller than the $1.19\%$ of the count rate in the same detector, so recovering the
mode from the mean energy requires a closer source than recovering it from the counts
does.

We do not go into flavor oscillations in depth. However, it is worth noting that both
detectors count mainly inverse beta decays, so the detected modulation follows the
$\bar\nu_e$ flux arriving at Earth. Under adiabatic MSW conversion, about $30\%$ of this
flux is original $\bar\nu_x$ for the normal mass ordering and nearly all of it for the
inverted one \citep{dighe:03,mirizzi:16}, and the radial mode modulates the $\nu_x$
luminosity only about half as strongly as the $\bar\nu_e$ luminosity. Repeating the
calculation around $t-t_\mathrm{b}=3.03$\,s with adiabatic MSW conversion changes the
number of events by at most $11\%$, but reduces the fractional amplitude of the count rate
to ${\sim}0.85$ (normal ordering) and ${\sim}0.55$ (inverted ordering) times its
unconverted value. The IceCube detection at $3.5$\,kpc then requires a source at
${\simeq}3.2$ and ${\simeq}2.3$\,kpc, respectively.

\subsection{Light curves}
\label{sec:lightcurves}

We remind the reader that all of the supernova simulations are BH-forming models
\citep{eggenberger_andersen:26}. Since the BH forms at different times, and since
progenitors with more massive carbon--oxygen (CO) cores drain more of the explosion energy before the shock
reaches the envelope, the resulting explosion energies vary between $2\times10^{49}$ and
$3\times10^{51}$\,erg. All progenitors except the 20.47 and 21.59\,$M_\odot$ models are
evolved with a reduced mass-loss rate and therefore retain an appreciable fraction of their
envelopes. The explosion energies, BH masses and ejected masses, as well as the ejected
masses of many elements, are compiled in Table~\ref{tab:composition}.

\begin{table*}[ht!]
    \centering
    \caption{Explosion and ejecta properties of the 18 BHSN models. The columns give the
    explosion energy $E_\mathrm{exp}$, the final gravitational mass of the BH,
    $M_\mathrm{BH}$ \citep{eggenberger_andersen:26}, the total ejected mass $M_\mathrm{ej}$,
    and the ejected masses of H, He, C, N, the alpha elements from O to Ca, and $^{56}$Ni.
    All masses are in $M_\odot$, except for Si and S ($10^{-2}\,M_\odot$) and Ar and Ca
    ($10^{-3}\,M_\odot$). Each mass is the sum of three parts, with radii
    taken at BH formation: the escaping particles inside $10^{10}$\,cm, with their SkyNet
    compositions; the progenitor material between $10^{10}$ and $10^{11}$\,cm, weighted by
    the fraction of each mass shell that escapes \citep{eggenberger_andersen:26}; and the
    progenitor envelope outside $10^{11}$\,cm, all of which is ejected. Elements are summed
    over their isotopes and labelled with the mass number of the most abundant one, which
    holds more than 94\% of each element in every model. Radioactive isotopes are not
    decayed. The listed species make up 99.7--99.9\% of $M_\mathrm{ej}$.}
    \label{tab:composition}
    \footnotesize
    \setlength{\tabcolsep}{4pt}
    \begin{tabular}{lrrrrrrrrrrrrrrr}
    \hline\hline
    ZAMS & $E_\mathrm{exp}$ & $M_\mathrm{BH}$ & $M_\mathrm{ej}$ & $^{1}$H & $^{4}$He & $^{12}$C & $^{14}$N & $^{16}$O & $^{20}$Ne & $^{24}$Mg & $^{28}$Si &
      $^{32}$S & $^{36}$Ar & $^{40}$Ca & $^{56}$Ni \\
    ($M_\odot$) & ($10^{51}$\,erg) & ($M_\odot$) & ($M_\odot$) & ($M_\odot$) & ($M_\odot$) & ($M_\odot$) & ($M_\odot$) & ($M_\odot$) & ($M_\odot$) &
      ($M_\odot$) & ($10^{-2}$) & ($10^{-2}$) & ($10^{-3}$) &
      ($10^{-3}$) & ($M_\odot$) \\
    \hline
    20    & 2.51 & 2.8 & 16.4 & 8.0 & 6.0 & 0.26 & 0.04 & 1.49 & 0.21 & 0.13 & 8.2 & 3.16 & 6.9 & 6.9 & 0.115 \\
    20.47 & 2.24 & 3.9 & 11.6 & 5.4 & 4.8 & 0.21 & 0.04 & 0.72 & 0.12 & 0.03 & 6.9 & 3.64 & 7.7 & 7.7 & 0.077 \\
    21.59 & 1.86 & 3.9 & 11.5 & 5.0 & 4.9 & 0.22 & 0.04 & 1.04 & 0.14 & 0.07 & 6.5 & 2.59 & 5.3 & 5.2 & 0.063 \\
    27    & 1.19 & 6.4 & 19.0 & 9.0 & 7.9 & 0.29 & 0.07 & 1.39 & 0.21 & 0.08 & 2.9 & 0.95 & 2.1 & 2.0 & 0.023 \\
    28    & 1.73 & 6.9 & 19.0 & 8.6 & 7.9 & 0.28 & 0.07 & 1.56 & 0.27 & 0.10 & 4.3 & 1.86 & 4.2 & 4.5 & 0.091 \\
    29    & 0.81 & 7.8 & 19.3 & 9.2 & 8.4 & 0.25 & 0.08 & 1.00 & 0.20 & 0.06 & 2.3 & 0.97 & 2.1 & 1.9 & 0.024 \\
    30    & 1.03 & 7.9 & 19.6 & 9.0 & 8.4 & 0.29 & 0.08 & 1.38 & 0.28 & 0.08 & 2.8 & 1.15 & 2.5 & 2.3 & 0.033 \\
    31    & 0.92 & 8.5 & 20.1 & 9.4 & 8.7 & 0.30 & 0.08 & 1.12 & 0.28 & 0.08 & 2.2 & 1.06 & 2.3 & 2.0 & 0.034 \\
    33    & 0.90 & 10.7 & 19.0 & 8.6 & 8.6 & 0.31 & 0.08 & 0.93 & 0.30 & 0.08 & 1.8 & 0.93 & 2.1 & 1.8 & 0.006 \\
    36    & 0.90 & 12.4 & 19.5 & 8.7 & 9.1 & 0.25 & 0.09 & 0.80 & 0.28 & 0.08 & 3.4 & 1.91 & 4.2 & 3.9 & 0.065 \\
    37    & 3.02 & 11.9 & 20.5 & 8.3 & 9.2 & 0.30 & 0.09 & 1.62 & 0.46 & 0.13 & 6.5 & 3.69 & 8.7 & 9.6 & 0.150 \\
    39    & 3.00 & 11.7 & 22.3 & 8.8 & 9.8 & 0.36 & 0.09 & 2.17 & 0.61 & 0.14 & 8.6 & 5.10 & 11.8 & 12.6 & 0.139 \\
    45    & 0.70 & 19.4 & 16.9 & 7.0 & 9.2 & 0.05 & 0.09 & 0.29 & 0.09 & 0.03 & 5.5 & 3.61 & 7.7 & 7.6 & 0.034 \\
    51    & 0.10 & 22.8 & 18.0 & 7.9 & 9.8 & 0.01 & 0.11 & 0.04 & 0.03 & 0.01 & 1.4 & 0.71 & 1.5 & 1.2 & 0.001 \\
    54    & 0.17 & 22.9 & 20.4 & 8.8 & 11.3 & 0.02 & 0.13 & 0.05 & 0.03 & 0.01 & 1.5 & 0.73 & 1.5 & 1.2 & 0\phantom{.000} \\
    56    & 0.05 & 24.9 & 18.9 & 8.0 & 10.7 & 0.01 & 0.12 & 0.04 & 0.03 & 0.01 & 1.3 & 0.67 & 1.4 & 1.1 & 0\phantom{.000} \\
    57    & 0.07 & 23.5 & 22.4 & 10.0 & 12.1 & 0.01 & 0.15 & 0.04 & 0.03 & 0.02 & 1.6 & 0.80 & 1.7 & 1.4 & 0\phantom{.000} \\
    60    & 0.02 & 25.6 & 21.6 & 9.4 & 11.9 & 0.01 & 0.14 & 0.04 & 0.03 & 0.02 & 1.5 & 0.77 & 1.6 & 1.3 & 0\phantom{.000} \\
    \hline
    \end{tabular}
\end{table*}

Figure~\ref{fig:light_curves} shows the bolometric light curves for a large selection of the
BHSN models, computed as described in Section~\ref{sect:lightcurves_methods}. With
5.0--10.0\,$M_\odot$ of hydrogen and 4.8--12.1\,$M_\odot$ of helium in the ejecta, every
light curve shows a plateau after the peak from shock breakout: a long phase of slowly
changing luminosity during which the energy deposited by the shock is released as the
hydrogen recombines. We take the end of the plateau, $t_\mathrm{p}$, as
the time of steepest decline at the end of this phase, which is close to the midpoint of
the drop obtained with the fitting function of \citet{olivares:10}, and
$L_{50}$ as the luminosity 50\,d after breakout \citep{goldberg:19}. The modeled light curves fall into two clear groups. The 13 models up to
45\,$M_\odot$ have $L_{50}=10^{42.4}$--$10^{43.0}$\,erg\,s$^{-1}$ and plateaus that end
between 84 and 174\,d, after which they settle onto a tail powered by radioactive decay.
The four models of 51\,$M_\odot$ and above are about an order of magnitude fainter, with
$L_{50}=10^{41.2}$--$10^{41.7}$\,erg\,s$^{-1}$. Their luminosity rises slowly, by
${\sim}0.3$\,dex, to a maximum at 166--222\,d, and the plateau lasts until 287--366\,d.
Since they eject almost no $^{56}$Ni, the luminosity then falls by more than an order of
magnitude within ${\sim}20$\,d, without a radioactive tail. We do not include the
60\,$M_\odot$ model, whose plateau is even longer, as it would clutter the figure. The two groups would most likely
be smoothly bridged with a larger progenitor sample between 39 and 51\,$M_\odot$.

\begin{figure*}[ht!]
    \centering
    \includegraphics[width=\linewidth]{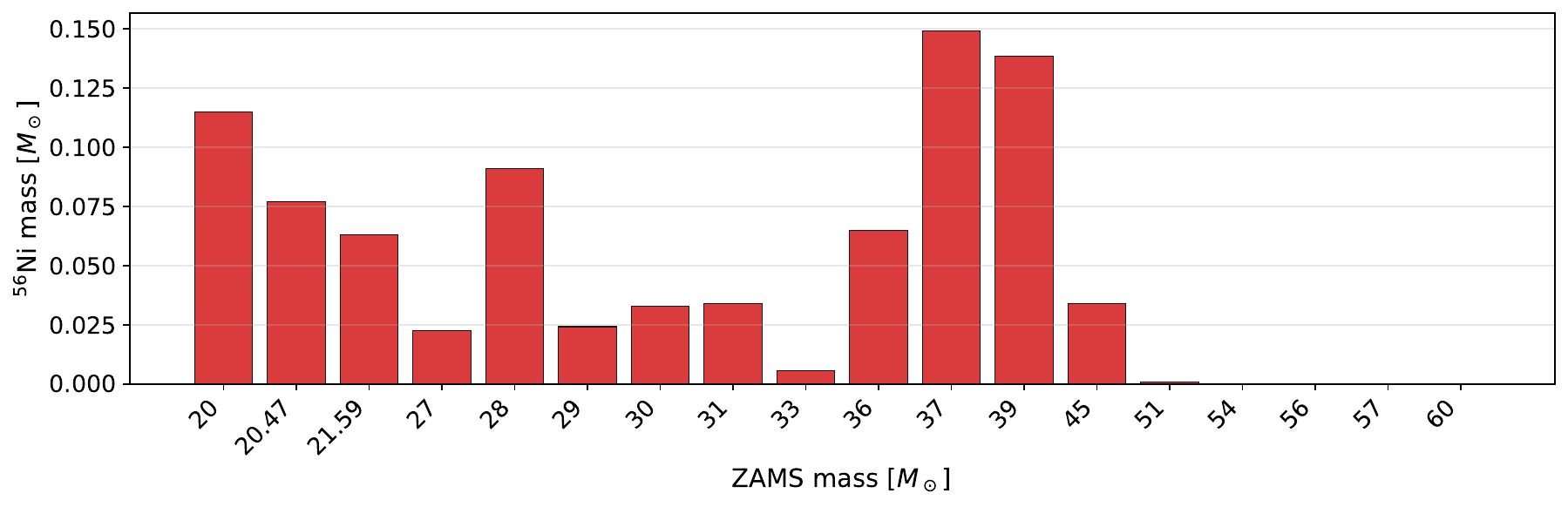}
    \caption{$^{56}$Ni mass ejected in each of the 18 BHSN models, also listed in
    Table~\ref{tab:composition}. The two most energetic explosions, 37 and 39\,$M_\odot$,
    eject the most $^{56}$Ni, 0.15 and $0.14\,M_\odot$, respectively. The 51\,$M_\odot$ model ejects only
    $7\times10^{-4}\,M_\odot$, and the models of 54\,$M_\odot$ and above eject none, since
    the inner layers where $^{56}$Ni forms fall into the BH. The decay of this $^{56}$Ni
    powers the light-curve tails in Figure~\ref{fig:light_curves}.}
    \label{fig:ni56_barplot}
\end{figure*}

\begin{figure*}[ht!]
    \centering
    \includegraphics[width=0.6\linewidth]{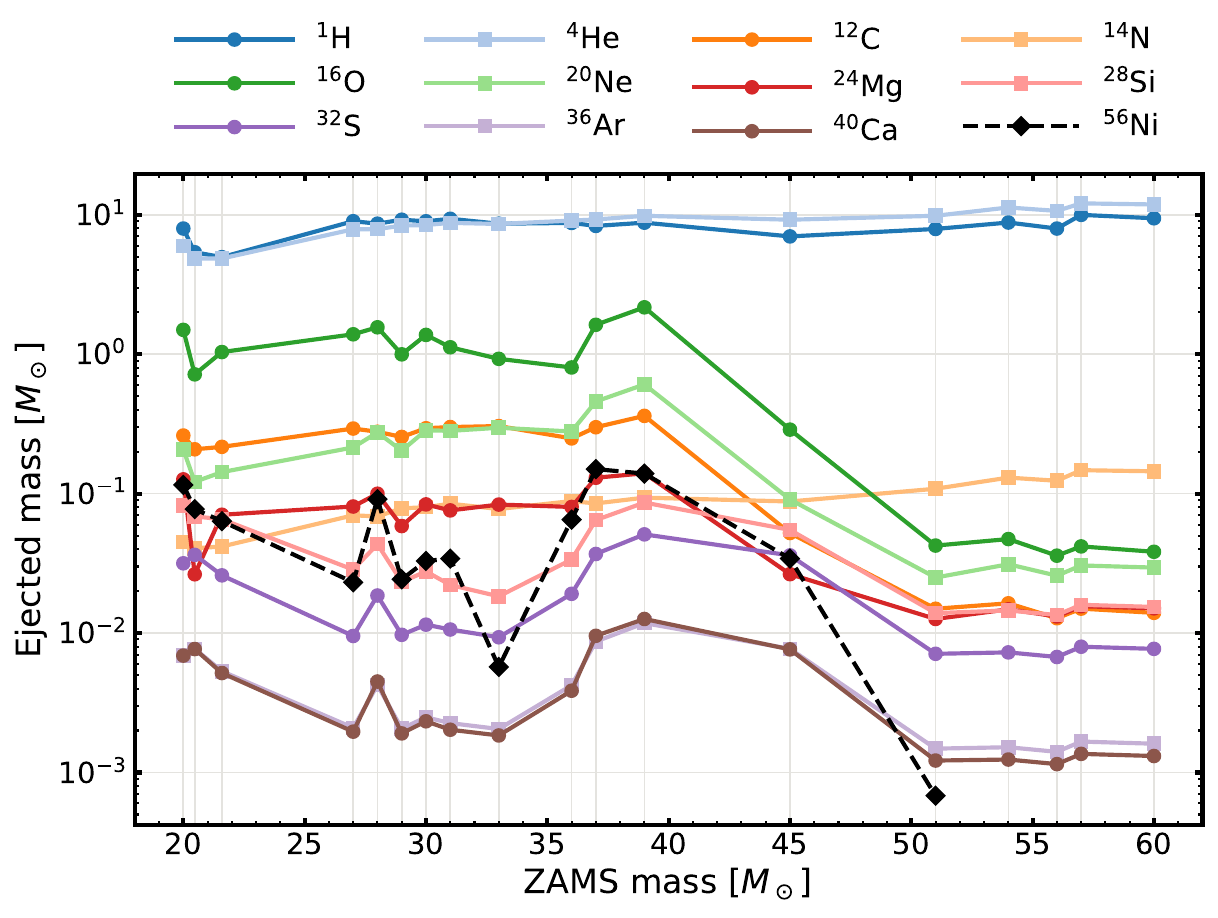}
    \caption{Ejected masses of hydrogen, helium, carbon, nitrogen, the alpha elements and
    $^{56}$Ni against ZAMS mass (Table~\ref{tab:composition}). As in the table, each element
    is summed over its isotopes and labelled with its most abundant one. The models of
    54\,$M_\odot$ and above eject no $^{56}$Ni.}
    \label{fig:ejected_elements}
\end{figure*}

Within each group, the differences follow mainly the explosion energy: above
27\,$M_\odot$ the ejecta masses lie between ${\sim}17$ and $22\,M_\odot$
\citep{eggenberger_andersen:26}, while the explosion energies span two orders of
magnitude. As expected, more energetic explosions give brighter and shorter plateaus
\citep{kasen:09,dessart:13,sukhbold:16}. The two most energetic
models, 37 and 39\,$M_\odot$, have the brightest plateaus, at
$L_{50}=10^{43.0}$\,erg\,s$^{-1}$, but these end at 130--134\,d, compared with
140--174\,d for the other models between 27 and 45\,$M_\odot$. At the other end, the
models of 51\,$M_\odot$ and above explode with only ${\sim}10^{49}$--$10^{50}$\,erg and
unbind little more than the hydrogen envelope \citep{eggenberger_andersen:26}, which gives
their faint and very long plateaus. The 20, 20.47 and 21.59\,$M_\odot$ models have the
shortest plateaus of all, ending at 84--103\,d. They combine high explosion energies with
the smallest ejecta masses in the sample, 11.5--16.4\,$M_\odot$, and the smallest
progenitor radii, ${\sim}8\times10^{13}$\,cm against $1.1$--$1.8\times10^{14}$\,cm for the
other models. Their plateaus also have a different shape. The other models between 27 and
45\,$M_\odot$ brighten slightly after a dip at ${\sim}20$--$25$\,d, reaching a broad
maximum at 55--100\,d, whereas these three decline slowly from ${\sim}30$\,d onwards.

The $^{56}$Ni masses are shown in Figure~\ref{fig:ni56_barplot} and listed in
Table~\ref{tab:composition}, and range from zero to $0.15\,M_\odot$. The largest amounts are
made in the two most energetic models, 37 and 39\,$M_\odot$, with $0.150$ and
$0.139\,M_\odot$, followed by the 20\,$M_\odot$ model with
$0.115\,M_\odot$. The models of 54\,$M_\odot$ and above eject no $^{56}$Ni, and the
51\,$M_\odot$ model only $7\times10^{-4}\,M_\odot$. These models have the most massive CO cores,
which hold a large binding energy that the explosion budget at BH formation has to
overcome. As a result, the products of explosive burning, such as $^{56}$Ni, do not follow
the shock all the way to breakout but fall into the BH instead
\citep{eggenberger_andersen:26}.

The ejected masses of hydrogen, helium, carbon, nitrogen and the alpha elements are listed
in Table~\ref{tab:composition} and shown in Figure~\ref{fig:ejected_elements}. Up to
39\,$M_\odot$, the models eject
0.7--2.2\,$M_\odot$ of oxygen, with no clear trend with ZAMS mass, and the most energetic
models, 37 and 39\,$M_\odot$, eject the most. Si, S, Ar and Ca rise and fall with
$^{56}$Ni from model to model, since they are made by explosive burning in the same inner
layers. From 45\,$M_\odot$ upwards, most of the CO core falls into the BH. The
45\,$M_\odot$ model ejects $0.29\,M_\odot$ of oxygen, and the models of 51\,$M_\odot$ and
above only ${\sim}0.04\,M_\odot$. Their ejecta are essentially the hydrogen envelope, where
the elements heavier than oxygen keep the star's initial composition. Nitrogen, however,
outweighs oxygen by a factor of about three, since the CNO cycle has turned much of the
carbon and oxygen into nitrogen during hydrogen burning, and mixing has brought this
material up into the envelope. Because the ejected oxygen depends on how much of the CO
core escapes rather than on the ZAMS mass, progenitor masses inferred from oxygen lines in
nebular spectra \citep{jerkstrand:12,jerkstrand:14} would be too low for BH-forming
explosions. Indeed, nebular-phase studies of Type II supernovae, most of them Type IIP,
still find few or no progenitors above about 20\,$M_\odot$
\citep{jerkstrand:14,valenti:16,fang:25}, with SN~2015bs as a possible exception
\citep{anderson:18}. Our 33, 36 and 45\,$M_\odot$ models eject
only 0.29--0.93\,$M_\odot$ of oxygen, yet still have a radioactive tail. BH-forming
explosions of massive stars could therefore hide among Type IIP supernovae that seem to
come from lower-mass progenitors.

The models up to 45\,$M_\odot$ would presumably be classified as Type IIP supernovae, with $^{56}$Ni
masses within the range inferred for observed events \citep{muellert:17,anderson:19,rodriguez:21}. For these models, nothing in the light curve directly points to a BH at the centre. That
information is carried instead by the neutrino and GW signals, which end abruptly at BH
formation (Sections~\ref{sec:gw} and \ref{sec:neutrinos}). The models of 51\,$M_\odot$
and above are comparable in luminosity to low-luminosity Type II supernovae
\citep{spiro:14,das:25,das:26}, but their plateaus last two to three times longer and end without
a radioactive tail. The missing tail is the clearest sign in the light curve that the
inner star has fallen into the BH.

Our light curves include no energy input from the BH, however. If the infalling matter
carries enough angular momentum, either from the rotation of the progenitor
\citep{macfadyen:01} or built up stochastically during the explosion \citep{burrows:23}, an
accretion disk can form around the BH, with outflows that could inject energy into the ejecta
at late times and brighten the light curve \citep{dexter:13,moriya:19}.

\section{Discussion}
\label{sec:discussion}

\subsection{The mode frequency at BH formation}

\begin{figure}[ht!]
    \centering
    \includegraphics[width=\columnwidth]{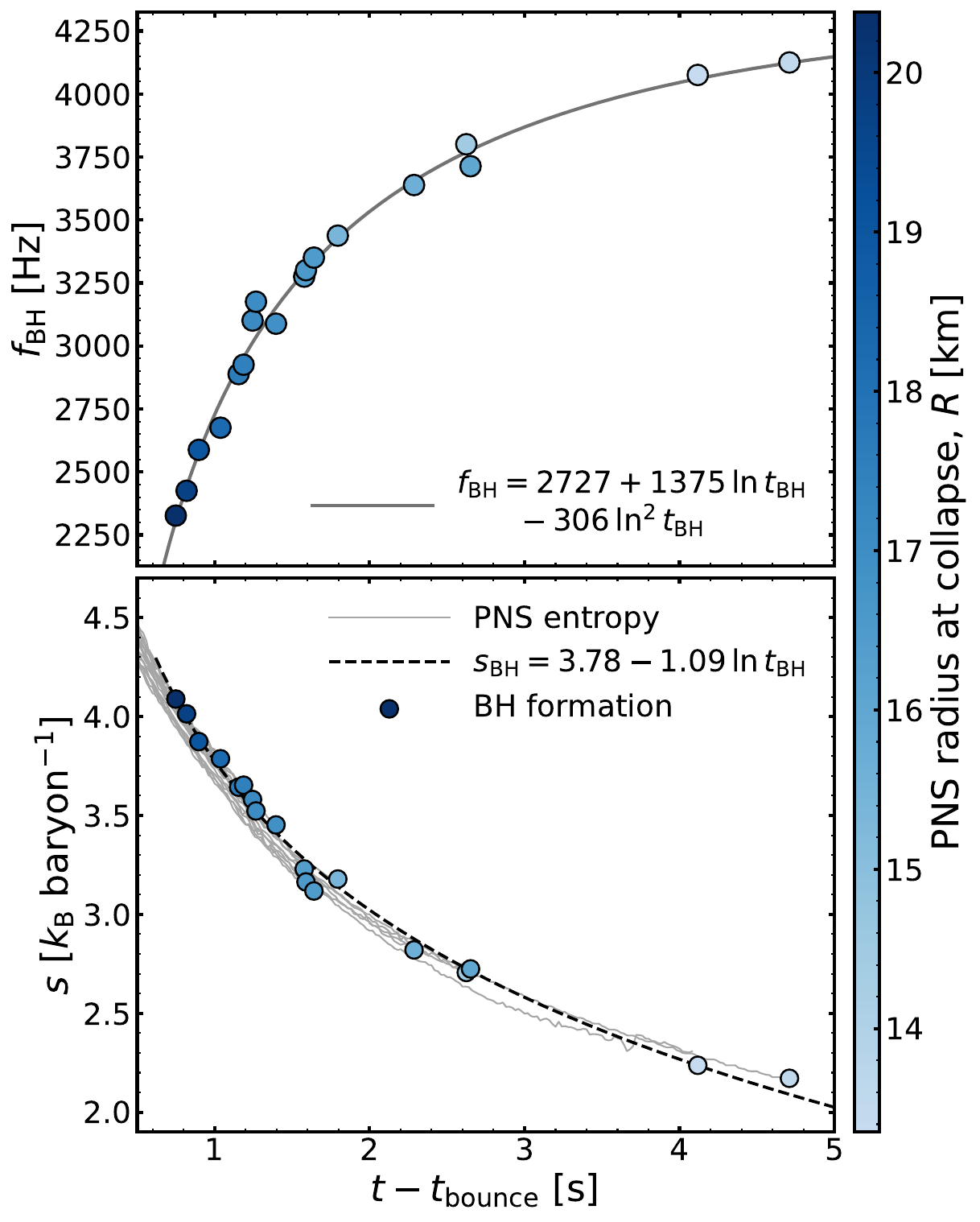}
    \caption{\textit{Top:} frequency of the dominant GW mode at BH
    formation, $f_\mathrm{BH}$, against the time of BH formation for all 18 BHSN models.
    The curve is a least-squares quadratic in $\ln t_\mathrm{BH}$, which fits the models
    with an rms deviation of 53\,Hz. \textit{Bottom:} characteristic PNS
    entropy \citep{eggenberger_andersen:26} against time after bounce (grey lines), its
    value at BH formation (circles), and a least-squares fit to the latter (dashed). In
    both panels, the circles are coloured by the PNS radius at BH formation. While all
    models collapse at a similar baryonic mass, $2.33$--$2.45\,M_\odot$, the radius spans
    $13.4$--$20.4$\,km and therefore primarily sets the frequency. A later collapse leaves
    a cooler and more compact PNS, which oscillates at a higher frequency.}
    \label{fig:fBH_vs_tBH}
\end{figure}

Figure~\ref{fig:fBH_vs_tBH} summarises the state of the PNS at BH formation. Its top panel
shows the frequency of the dominant mode at BH formation, $f_\mathrm{BH}$, against the time
of BH formation, $t_\mathrm{BH}$. Across the suite,
$f_\mathrm{BH}$ ranges from ${\sim}2300$ to ${\sim}4100$\,Hz and rises almost monotonically
with $t_\mathrm{BH}$, and a quadratic in $\ln t_\mathrm{BH}$ fits the models with an
rms deviation of 53\,Hz. Both
quantities could be measured from a single nearby event, $t_\mathrm{BH}$ as the interval
between bounce, marked by the onset of the neutrino signal, and the abrupt end of the
neutrino and GW signals.

The PNS collapses close to the maximum baryonic mass of a constant-entropy SFHo star,
$M^\mathrm{max}(s)$, which depends on the entropy $s$
\citep{schneider:20,eggenberger_andersen:26}. Over the entropies reached at collapse,
$M^\mathrm{max}(s)$ varies only between $2.35$ and $2.40\,M_\odot$, and every model collapses
within $0.05\,M_\odot$ of it, so the baryonic mass at BH formation is similar in all
models, $2.33$--$2.45\,M_\odot$. A PNS that collapses later has cooled for longer and
contracted further, so the radius at collapse, which spans $13.4$--$20.4$\,km, decreases
with $t_\mathrm{BH}$ (the colour bar in Figure~\ref{fig:fBH_vs_tBH}), and the PNS oscillates at
a higher frequency. Universal relations
express mode frequencies through combinations of mass and radius such as the surface gravity
$M/R^{2}$ or the mean density $\sqrt{M/R^{3}}$ \citep{torresforne:19b,sotani:21}. Across the
suite, however, the baryonic mass varies by only 5\% and the radius by about 40\%, so that
any such combination is in practice set by the radius, and $f_\mathrm{BH}$ correlates with the
radius itself at least as closely (Pearson correlation coefficient $r=-0.98$) as with
$M/R^{2}$, $\sqrt{M/R^{3}}$ or the compactness $GM/Rc^{2}$ ($r=0.95$--$0.96$). The
progenitor enters through $t_\mathrm{BH}$. A more compact progenitor delivers a higher
accretion rate, so the PNS reaches the maximum mass sooner, while it is still comparatively
extended, and $f_\mathrm{BH}$ anti-correlates with $\xi_{2.5}$ ($r=-0.90$).

Our simulations combine Newtonian hydrodynamics with an effective general-relativistic
potential, which deepens the potential well but does not redshift the oscillation
frequencies. To estimate the effect, we compare $f_\mathrm{BH}$ with the empirical f-mode
relation of \citet{sotani:21}, obtained from a relativistic perturbation analysis of PNSs
evolving towards BH formation in spherically symmetric general-relativistic simulations.
Their relation requires the gravitational mass, which our calculation can underestimate
\citep{eggenberger_andersen:26} and the baryonic mass overestimates, so we evaluate it with
both. Either way it reproduces the
ordering of our models, but our $f_\mathrm{BH}$ is higher on average by a
factor of $1.29$--$1.38$. The inverse redshift factor at collapse,
$(1-2GM/Rc^{2})^{-1/2}=1.2$--$1.4$, is of the same size, in line with the
importance of relativistic effects for the GW frequencies of PNSs
\citep{mueller:13gw,westernacher:19}. The comparison is approximate, since a perturbation
analysis rests on approximations and numerical choices of its own, such as the Cowling
approximation adopted by \citet{sotani:21}, and their PNS surface lies at $2\times10^{11}$
rather than $10^{11}\,\mathrm{g\,cm^{-3}}$. Their relation is also calibrated on failed-supernova PNSs,
which are presumably hotter and collapse within 1.5\,s of bounce, whereas our simulations
follow the PNS for up to 4.7\,s. How well such a comparison holds across scenarios and
numerical setups remains open. Our point is simply a cautionary one: since the oscillation
frequencies in our simulations are not redshifted, the absolute values of $f_\mathrm{BH}$ may
be overestimated by roughly 30\%, whereas its rise with $t_\mathrm{BH}$ and its dependence on
the radius appear robust.

With these caveats, $t_\mathrm{BH}$ and $f_\mathrm{BH}$ form a pair of observables that probe
the hot PNS at the onset of collapse. All PNSs in the suite cool along a similar track
in the characteristic PNS entropy \citep{schneider:20,schneider:23,eggenberger_andersen:26}, as the grey
lines in the bottom panel of
Figure~\ref{fig:fBH_vs_tBH} show. The entropy at collapse, which spans
$2.2$--$4.1\,k_\mathrm{B}$\,baryon$^{-1}$ across the suite, therefore follows from the time
alone, $s_\mathrm{BH}\approx3.78-1.09\ln(t_\mathrm{BH}/1\,\mathrm{s})\,k_\mathrm{B}$\,baryon$^{-1}$
(dashed line in the bottom panel of Figure~\ref{fig:fBH_vs_tBH}). Computed in general relativity for several EOSs,
the relation between $t_\mathrm{BH}$ and $f_\mathrm{BH}$ could serve as a test of the
finite-temperature EOS, which a measured pair of values would either satisfy or not. Inferring the mass, radius and entropy of the PNS, and not just a combination of them, would go a long way towards constraining the nuclear EOS.

\section{Conclusions}
\label{sec:conclusions}

We have presented the GW, neutrino and light-curve signatures of the 18
BHSNe simulated in 2D axisymmetry by \citet{eggenberger_andersen:26}. These
progenitors span 20--60\,$M_\odot$ and $0.40\lesssim\xi_{2.5}\lesssim0.63$, and form a BH
0.75--4.7\,s after bounce while their explosions are still developing. Depending on when the
BH forms and how tightly bound the overlying CO core is, the final explosion energies range
over more than two orders of magnitude, from ${\sim}2\times10^{49}$ to
$3\times10^{51}$\,erg.

The light curve is the signal through which most BHSNe would be seen, and it divides the
models into two groups. The models up to 45\,$M_\odot$ eject 0.006--0.15\,$M_\odot$ of
$^{56}$Ni and resemble ordinary Type IIP supernovae, with
$L_{50}=10^{42.4}$--$10^{43.0}$\,erg\,s$^{-1}$, plateaus ending after 84--174\,d, and
with radioactive tails. There is no obvious feature in their light curves that points to a BH
at the centre. The models of
51\,$M_\odot$ and above explode with only ${\sim}10^{49}$--$10^{50}$\,erg, eject little
more than the hydrogen envelope and essentially no $^{56}$Ni, and give faint plateaus, with
$L_{50}=10^{41.2}$--$10^{41.7}$\,erg\,s$^{-1}$, that last until 287--366\,d and end
without a tail. They are as luminous as the low-luminosity Type II supernova SN~2018hwm,
whose ${\sim}130$\,d plateau is already considered unusually long \citep{reguitti:21,reguitti:21b}, and
one to two orders of magnitude brighter than the year-long transients predicted for failed
supernovae \citep{lovegrove:13,fernandez:18,ivanov:21,antoni:25}. A plateau as bright as those of low-luminosity Type II
supernovae, but lasting close to a year and ending without a radioactive tail, would
therefore point to a BHSN with a massive CO core. The more
energetic BHSNe may instead betray themselves through their oxygen. The ejected oxygen
reflects how much of the CO core escapes rather than the initial mass, so that the
33--45\,$M_\odot$ models eject only 0.29--0.93\,$M_\odot$ of it while keeping a
radioactive tail, and nebular spectra would assign them too low a progenitor mass
\citep{jerkstrand:14}. A Type IIP supernova whose nebular oxygen mass falls short of that
implied by the progenitor luminosity in pre-explosion images
\citep{smartt:09a,smartt:15} would thus be a BHSN candidate.

More broadly, we have shown that the light curves of BHSNe are highly diverse, ranging from ordinary-looking Type IIP supernovae
to faint transients lasting close to a year. Other stellar-evolution assumptions, such as the
mass-loss rate or the metallicity, would change, among other things, the mass of the
envelope, and with it the light curves. This diversity is perhaps the most important result
of this paper, since it forces us to consider that BHSNe may already be among the observed
supernovae. A closer comparison with archival observations, and with BHSN models from a wider
range of progenitors, is therefore warranted.

The GWs are dominated by a ridge that rises from ${\sim}100$\,Hz to
2.3--4.1\,kHz at BH formation. We studied these modes in detail using the 27\,$M_\odot$ model,
which forms a BH latest and is run at twice the baseline resolution. There, a linear
perturbation analysis identifies the dominant ridge with the $g_{1}$ mode below the power gap and the
f-mode above it, and the overtones with p-modes. In the spectrogram, the p-modes stand out
from the hazy background as distinct features after ${\sim}1.5$\,s, and the first p-mode has
risen above 10\,kHz by BH formation. Across the suite, the ridge frequency at BH formation, $f_\mathrm{BH}$, rises almost
monotonically with the time of BH formation, $t_\mathrm{BH}$. Every PNS collapses close to the
maximum baryonic mass of a constant-entropy SFHo star, at a similar mass of
$2.33$--$2.45\,M_\odot$ \citep{schneider:20,eggenberger_andersen:26}, but a later collapse
leaves a PNS that has cooled for longer and contracted further, to radii of
$13.4$--$20.4$\,km, so that in practice the radius sets $f_\mathrm{BH}$. Since all PNSs cool
along a similar track in time, $t_\mathrm{BH}$ also provides tight information on the characteristic PNS entropy at collapse.
Bounce and BH formation mark the onset and the abrupt end of the neutrino and GW signals, so
a single nearby event could provide both $t_\mathrm{BH}$ and $f_\mathrm{BH}$. Together, the two
combine information on the mass, radius and entropy of the PNS at collapse. Computed for
several EOSs in general relativity, which also redshifts the frequencies, their relation could
therefore test the finite-temperature EOS.

By analysing how the central density and the PNS radius vary over a wide range of
frequencies, we have shown that the PNS hosts a wealth of persistent oscillation modes,
beyond the quadrupolar ones that emit the GWs. Many of these modes, the
quadrupolar ones included, are imprinted on both quantities, and so appear at both the centre
and the surface of the PNS. The strongest of them in the central density we identify as
the fundamental radial ($\ell=0$, $n=0$) mode of the PNS, present in all models. The central density and the PNS radius oscillate at its frequency coherently and in
antiphase. At early times, the mode lies just below the dominant quadrupolar mode in
frequency, but unlike the non-radial modes, its frequency reaches a maximum of
${\sim}1200$--2860\,Hz at roughly 60--85\% of the time to BH formation and then falls at an accelerating
rate, heading towards zero at BH formation. The decline is the softening of the net restoring force expected as the PNS approaches its maximum
mass, where the frequency of the fundamental radial mode vanishes
\citep{harrison:65,sorkin:82}, consistent with general-relativistic simulations and
perturbative analyses of BH-forming collapse, both rapidly rotating
\citep{cerda:13,torresforne:19} and spherically symmetric \citep{sotani:21}. We remark that, upon inspection, the mode is also seen in the
3D BH-forming model presented briefly in \citet{eggenberger_andersen:26} and
at length in \citet{kovalenko:26}. A radial oscillation of a spherical star does not radiate, yet the mode
appears clearly in the strain of the two models in which it develops most strongly, the
21.59 and 27\,$M_\odot$ models. Although couplings between radial and
non-radial modes are perhaps expected, on a deformed background or at second order
\citep{passamonti:05,passamonti:07,torresforne:19}, the precise mechanism that drives
non-radial motion at the frequency of the $\ell=0$, $n=0$ mode remains to be understood.

At 10\,kpc, the neutrino signals remain detectable in IceCube and in a 100\,kt
water-Cherenkov detector until they end abruptly at BH formation. The total number of
IceCube events falls with progenitor compactness (Equation~\ref{eq:n_icecube_xi_d}),
opposite to the trend for ordinary core-collapse supernovae
\citep{oconnor:13,horiuchi:17,choi:25b}.
The radial mode also
modulates the neutrino emission, most strongly in $\bar\nu_e$, and with it the IceCube count
rate, by at most ${\approx}2\%$, a third of which comes from the modulated mean energy. Within
a 200\,ms window the expected single-trial detection significance is $4.5\sigma$ at 3.5\,kpc
without flavor conversion,
and since the mode persists for more than 3\,s, a search that
follows its drifting frequency would reach further. In a water-Cherenkov detector the mode also
appears in the mean energy of the detected events, but only for a source within
${\sim}0.3$\,kpc.

\begin{acknowledgments}
We thank Pablo Cerd\'a-Dur\'an, Alejandro Torres-Forn\'e, Dimitra Tseneklidou, and
Philipp Podsiadlowski for valuable discussions that benefited this study. We thank Sean M. Couch
for contributions to the development of the core-collapse supernova extension of FLASH used in
this work. This work is supported by the Swedish Research Council (Project No.
2020-00452). The computations were enabled by resources provided by the National Academic
Infrastructure for Supercomputing in Sweden (NAISS), partially funded by the Swedish
Research Council through grant agreement no. 2022-06725. This work received support from the
EDUCATE excellence centre funded by the Swedish Research Council through grant Dnr 2022-06627.
SZ is supported by the National Natural Science Foundation of China (NSFC, grant
No. 12473031), the Yunnan Revitalization Talent Support Program--Young Talent project, and the
Yunnan Science and Technology Program (grant No. 202501AS070078).

Claude (Anthropic), mainly the Opus 5.5 model, was used to suggest language edits, help with
\latex\ formatting,
check the manuscript for consistency, and occasionally help find references and discuss the
analysis. The first author reviewed all suggestions and revised them where needed. The authors
take full responsibility for the content of this paper.
\end{acknowledgments}

\software{FLASH \citep{fryxell:00}, NuLib \citep{oconnor:15a}, SkyNet \citep{lippuner:17b}, SNEC \citep{morozova:15}, SNEWPY \citep{baxter:21,baxter:22}, SNOwGLoBES \citep{snowglobes:21}, Matplotlib \citep{hunter:07}, NumPy \citep{harris2020array}, SciPy \citep{2020SciPy-NMeth}, yt \citep{turk:11}, h5py \citep{collette_python_hdf5_2014}}

\bibliographystyle{aasjournal}

\end{document}